\documentclass[a4paper,11pt]{article}
\usepackage{jheppub}
\usepackage[T1]{fontenc}
\usepackage{subcaption}
\usepackage[section]{placeins}
\usepackage{fix-cm}
\usepackage{mathtools}
\usepackage{physics}

\DeclareRobustCommand{\figref}[1]{Fig.~\ref{#1}}
\DeclareRobustCommand{\eqnref}[1]{Eq.~\eqref{#1}}
\AtBeginDocument{\addtolength{\emergencystretch}{2em}}

\hypersetup{
  pdftitle={The Ramp in Partially Entangled Thermal States: From JT Path Integrals to On-Shell Wormholes},
  pdfauthor={Pan Li}
}

\title{The Ramp in Partially Entangled Thermal States: From JT Path Integrals to On-Shell Wormholes}
\author{Pan Li}
\affiliation{Kavli Institute for Theoretical Sciences (KITS) and School of Quantum, University of Chinese Academy of Sciences, Beijing 100190, China}
\emailAdd{lipan@ucas.ac.cn}
\abstract{We study the ramp in the return probability of partially
entangled thermal states (PETS) directly from gravitational
path integrals. In Jackiw--Teitelboim gravity, we show that
a genus-one wormhole with two asymptotic boundaries gives
rise to a ramp proportional to $|t_Lt_R|$ through two
independent twist integrations. As an explicit higher-dimensional example, we construct
a corresponding on-shell wormhole in three-dimensional
gravity, consisting of
two double cones joined by spherically symmetric thin
shells. The same time dependence
arises from two independent relative time-translation zero
modes. Both results agree with the boundary prediction based
on random matrix theory and the eigenstate thermalization
hypothesis, providing a gravitational realization of the
ramp in black hole state dynamics beyond the thermofield double.}
\toccontinuoustrue

\begin{document}
\maketitle

\clearpage

\section{Introduction}
\label{sec:intro}

The Bekenstein--Hawking entropy~\cite{Bekenstein:1973Entropy,Hawking:1975Particle}
shows that black holes have finite entropy related to $\hbar$, suggesting that black holes may be
regarded as quantum statistical systems. Identifying the underlying energy
spectrum and microstates, however, remains a difficult problem in
general.\footnote{Microscopic state counting is available in certain special
cases, such as for some supersymmetric black holes~\cite{Strominger:Vafa:1996},
but remains elusive for more general black holes, such as the Schwarzschild
black hole.}

One approach is to directly investigate a candidate UV-complete theory of
quantum gravity, such as string theory. Recent developments, however, have opened
up a different avenue: even without knowledge of the UV completion theory,
nontrivial information about the structure of the energy spectrum can be
extracted from the gravitational path integral formalism, in
particular from wormhole configurations~\cite{Saad:2019lba,Penington:2019kki,Almheiri:2019qdq,Saad:2018bqo}.

For example, Euclidean wormholes have played a crucial role
in advancing our understanding of the Page curve~\cite{Penington:2019kki,Almheiri:2019qdq}.
A key insight revealed by Euclidean wormholes is that
two semiclassical black hole states that are orthogonal
at the perturbative level can have a nonzero overlap
at the nonperturbative level~\cite{Penington:2019kki,Almheiri:2019qdq,Chandra:2022fwi,Balasubramanian:ShellMicrostates:2024}.
The statistics of these overlaps reveal the finite
dimensionality of the space of microstates associated
with a given macroscopic black hole.

Even more surprisingly, gravitational path integrals can
probe finer statistical properties of the black hole energy
spectrum, such as correlations between energy levels. This development stems from studies of the connection between black holes and quantum \mbox{chaos~\cite{Shenker:2013pqa,Shenker:2013yza,Shenker:2014cwa,Maldacena:2015waa,Cotler:2016fpe}}, particularly in low-dimensional theories of gravity such as Jackiw--Teitelboim (JT) gravity~\mbox{\cite{Saad:2019lba,Stanford:JTEnsembles:2019,Altland:2022xqx,Blommaert:Eigenbranes:2019,Saad:2018bqo,Blommaert:2022lbh,Saad:2022kfe,Chen:2023hra}}. While much of this progress has been made in JT gravity,
some of the underlying gravitational mechanisms extend
to higher dimensions, as exemplified by the double-cone
\mbox{wormhole~\cite{Saad:2018bqo,Cotler:ConstrainedInstantons:2020,Cotler:Wormholes:2021,Chen:2023hra}} discussed below.

A standard probe of spectral correlations is the spectral
form factor (SFF), which is obtained by analytic continuation
of the product of two partition functions,
\begin{equation}
    \mathrm{SFF}(\beta,t)
    =
    Z(\beta+it)Z(\beta-it)
    =
    \sum_{m,n}
    e^{-\beta(E_m+E_n)}
    e^{-it(E_m-E_n)}.
    \label{eq:spectral-form-factor}
\end{equation}

The SFF naturally admits a gravitational description in terms of
a two-boundary path integral. A particularly elegant gravitational realization of the SFF
is provided by the double-cone wormhole~\cite{Saad:2018bqo}, which is a saddle point of the two-boundary gravitational path integral in the microcanonical ensemble and reproduces the ramp in the microcanonical SFF. This provides a gravitational manifestation of energy-level repulsion.

Since the ramp is governed by spectral correlations,
it persists under sufficiently smooth dressings
of the spectral sum. A concrete example is the late-time thermal two-point function,
which can be viewed as a spectral form factor dressed by
operator matrix elements. In gravity, this dressing could be
realized by matter fields.
In JT gravity, Saad~\cite{Saad:LateTime:2019} showed that the
corresponding ramp is reproduced by the handle-disk wormhole
with matter geodesics. More recently,
Stanford and Yang~\cite{Stanford:Yang:HandleDisk:2026} developed a semiclassical
saddle description of this contribution.

The normalized SFF also admits a natural interpretation
in terms of quantum state dynamics: it is the return
probability of the thermofield double (TFD) state
under time evolution on one side,\footnote{Since the TFD
state is invariant under the boost generated by $H_L-H_R$,
two-sided time evolution is equivalent to one-sided
evolution with $t=t_L+t_R$.}
\begin{equation}
P_{\mathrm{TFD}}(t)
=\frac{1}{Z(\beta)^2}
\left|\langle\mathrm{TFD}(\beta)|e^{-iH_Rt}|
\mathrm{TFD}(\beta)\rangle\right|^2
=\frac{Z(\beta+it)Z(\beta-it)}{Z(\beta)^2}.
\label{eq:tfd-return-probability}
\end{equation}
For studies of return probabilities in holography and quantum chaos, see~\cite{Papadodimas:2015jra,delCampo:TFDSurvival:2017,Numasawa:PureStates:2019,Saad:LateTime:2019,Stanford:2022fdt,Bahiru:Localization:2023,Alhassid:SpectralAutocorrelation:1993,TorresHerrera:CorrelationHole:2017,TorresHerrera:Quenches:2018,delCampo:TFDDecay:2018,Schiulaz:Thouless:2019,Shi:ChaoticEigenstates:2023,deBoer:MaximumIgnorance:2023}.

The ramp originates from universal spectral correlations
rather than the particular structure of the TFD state. The TFD state is dual to
a two-sided eternal AdS black hole~\cite{Maldacena:2001kr}. One naturally expects
more general semiclassical black hole states, which can be viewed
as suitable deformations of the TFD, to exhibit analogous ramp
contributions to their return probabilities at late times.

How, then, can we compute the ramp in the return
probability of such deformations of the TFD directly
from the gravitational path integral? 

To address this question, we consider a relatively tractable
class of semiclassical black hole states, namely partially
entangled thermal states (PETS)~\cite{Goel:PETS:2018},
and compute the ramp contribution to their return
probability directly from gravitational path integrals. First, we compute the ramp directly from the JT gravity path integral. The relevant contribution comes from a genus-one wormhole with two asymptotic boundaries. After summing over geodesic homotopy classes, the moduli-space integral reduces to one involving two independent twist zero modes, whose integrations produce the time dependence $|t_Lt_R|$.

Second, we construct a corresponding connected on-shell saddle in three-dimensional gravity for the PETS return probability. The saddle consists of two double cones joined by two spherically symmetric thin shells. Its on-shell action is independent of both evolution times, while two independent relative time-translation zero modes reproduce the same $|t_Lt_R|$ dependence.

We also obtain the corresponding boundary prediction using RMT spectral correlations and a generalized ETH ansatz~\cite{Sasieta:HeavyOperators:2022}, providing an independent benchmark for the gravitational calculations.

The rest of this paper is organized as follows. In \mbox{Sec.~\ref{sec:pets-states}}, we introduce PETS, discuss their state preparation and bulk geometry, and define their return probability. In \mbox{Sec.~\ref{sec:boundary-analysis}}, we derive the boundary predictions using RMT and ETH. In \mbox{Sec.~\ref{sec:jt-path-integral}}, we compute the ramp directly from the JT gravity path integral, first reviewing the geometric origin of the ramp in pure JT gravity and Saad's handle-disk calculation, and then extending the method to the PETS return probability. In \mbox{Sec.~\ref{sec:on-shell-wormhole}}, we construct the corresponding on-shell saddle in three-dimensional BTZ gravity with matter backreaction and evaluate its contribution in the microcanonical ensemble. Finally, we conclude in \mbox{Sec.~\ref{sec:conclusions-discussion}}. The disk contribution in JT gravity and the derivation of the trumpet wavefunction are presented in Appendices~\ref{sec:jt-disk} and~\ref{app:JT}, respectively.

\section{Partially entangled thermal states}
\label{sec:pets-states}
In this section, we review the basic properties of PETS. For some studies of these properties, see~\cite{Goel:PETS:2018,Jian:OperatorComplexity:2020,Goel:DoubleScaledSYK:2023,Gao:ModularFlow:2024,Dong:EntanglementWedge:2026,Sasieta:HeavyOperators:2022,Balasubramanian:ShellMicrostates:2024,Antonini:Cosmology:2023,deBoer:MaximumIgnorance:2023,Balasubramanian:Factorization:2024,Li:Factorisation:2024,Balasubramanian:Fluctuations:2024,Sasieta:InteriorMicrostates:2026}.

\subsection{State preparation and bulk geometry}
\label{sec:pets-preparation-geometry}
The Euclidean path integral of the boundary theory over a time interval of length \(\beta/2\) prepares the unnormalized TFD state
\begin{equation}
    \ket{\mathrm{TFD}(\beta)}
    =
    \sum_n e^{-\frac{\beta E_n}{2}}
    \ket{n}_L \ket{n}_R.
\label{eq:tfd-state}
\end{equation}
Through the AdS/CFT correspondence~\cite{Maldacena:2001kr}, its squared norm is given by
\begin{equation}
    \braket{\mathrm{TFD}(\beta)}{\mathrm{TFD}(\beta)}=Z(\beta)
    =
    \Tr\left(e^{-\beta H}\right)
    \approx
    e^{-I_E^{\mathrm{on\text{-}shell}}(\beta)}.
\label{eq:tfd-norm}
\end{equation}

Here $I_E^{\mathrm{on\text{-}shell}}(\beta)$ denotes the Euclidean on-shell action. This implies that the norm squared of the unnormalized TFD state is given by the thermal partition function, whose gravitational saddle is the Euclidean black hole at sufficiently high temperatures. This saddle geometry can be analytically continued to the Lorentzian two-sided Schwarzschild black hole.

By inserting matter sources on the Euclidean boundary, we can construct deformations of the TFD state. For suitable choices
of these deformations, the resulting state can be dual to a deformed two-sided Schwarzschild black hole.

PETS are constructed as follows~\cite{Goel:PETS:2018}.\footnote{The parameters $\beta_L$ and $\beta_R$ are merely Euclidean preparation parameters and should not be directly identified with the physical inverse temperatures.}
\begin{equation}
\lvert\Psi\rangle
\equiv
\sum_{m,n} e^{-\frac{\beta_LE_m+\beta_R E_n}{2}}
\mathcal{O}_{mn}
\ket{m}_L\ket{n}_R.
\label{eq:pets-state}
\end{equation}

We take $\mathcal{O}$ to be a heavy, spherically symmetric operator so that the corresponding bulk saddle solution is tractable. In the boundary CFT, a heavy operator dual to a thin shell can be constructed as a product of local scalar primary
operators distributed uniformly over the spatial sphere,
\begin{equation}
\mathcal{O}(\tau)
=
\prod_{i=1}^{n}
O_{\Delta}(\tau,\Omega_i),
\label{eq:shell-operator}
\end{equation}
where $\Delta$ is the scaling dimension of each local $O_\Delta$, and we take
\begin{equation}
1\ll\Delta\ll G^{-1},
\qquad
n\Delta\sim G^{-1}
\label{eq:shell-operator-scaling}
\end{equation}
in AdS units. In the continuum limit, the corresponding
bulk matter can be approximated by a spherically symmetric
thin shell of dust~\cite{Sasieta:HeavyOperators:2022}.

We can determine the gravitational saddle by computing the inner product of the PETS:
\begin{equation}
\begin{aligned}
   Z_{\mathcal{O}}(\beta_L,\beta_R)
    &\equiv \braket{\Psi}{\Psi}\\
    &=\Tr\left(
    e^{-\beta_L H}\mathcal{O}
    e^{-\beta_R H}\mathcal{O}^\dagger
    \right)\\
    &\approx \int
    \mathcal{D}g\mathcal{D}X
    \exp\left(-I_E[g,X]\right)\\
    &\approx e^{-I_E^{\mathrm{on\text{-}shell}}(\beta_L,\beta_R,\mathcal{O})}.
\end{aligned}
\label{eq:pets-norm-saddle}
\end{equation}
Here, $X$ denotes the coarse-grained bulk variables describing
the matter shell, and
$I_E^{\mathrm{on\text{-}shell}}
(\beta_L,\beta_R,\mathcal{O})$
is the on-shell Euclidean action of the dominant saddle,
including the backreaction of the thin shell.

\begin{figure}[t]
    \centering
    \captionsetup[subfigure]{hypcap=true}
    \begin{subfigure}[b]{.37\linewidth}
        \phantomsubcaption\label{fig:pets-euclidean-preparation}\includegraphics[width=\linewidth]{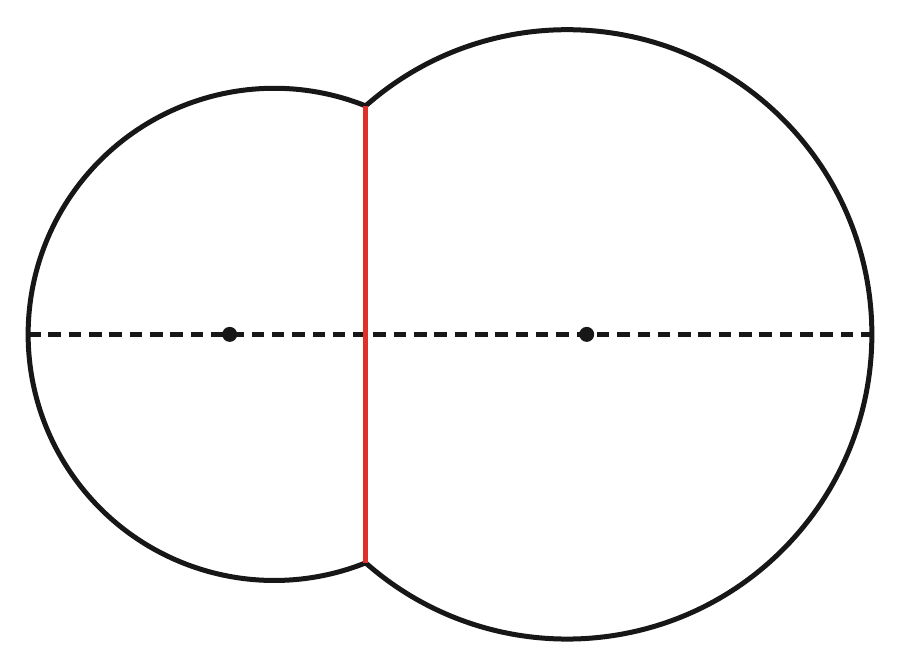}
    \end{subfigure}\hspace{.04\linewidth}\begin{subfigure}[b]{.37\linewidth}
        \phantomsubcaption\label{fig:pets-lorentzian-geometry}\includegraphics[width=\linewidth]{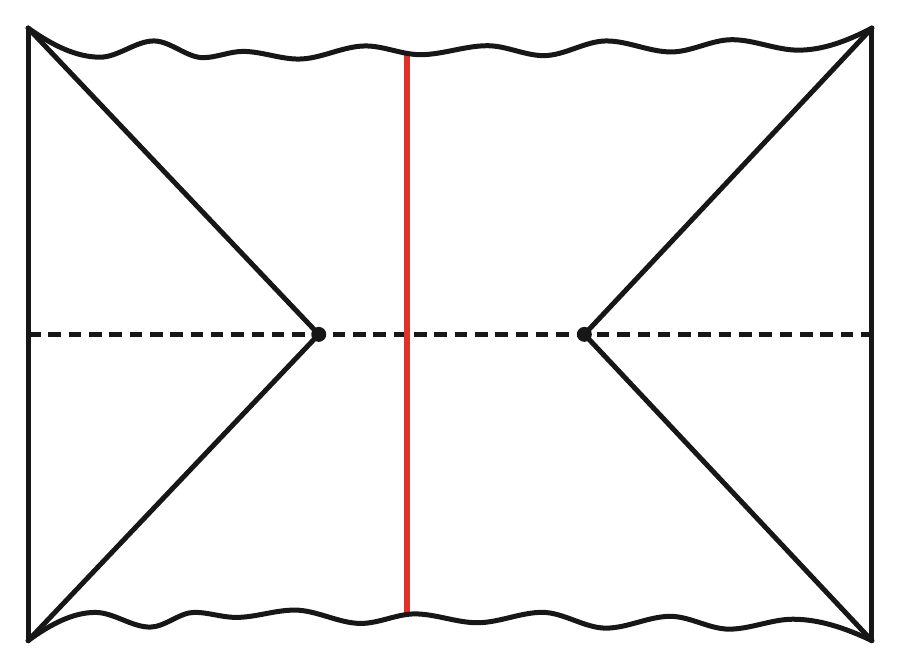}
    \end{subfigure}
    \caption{Euclidean preparation of the PETS (left) and the corresponding Lorentzian geometry (right). The red curve represents the spherically symmetric matter shell, which in the left panel separates the two boundary arcs of generally unequal length.}
    \label{fig:euclidean-pets}
\end{figure}

At the level of classical junction solutions, the backreaction
of the matter shell can deform the black hole interior while
preserving the Schwarzschild form of the exterior geometries.
The geometry consists of two Schwarzschild black hole regions,
joined across a spherically symmetric
thin shell according to the Israel junction conditions (see \mbox{\figref{fig:euclidean-pets}}). We use the same local junction conditions in \mbox{Sec.~\ref{sec:local-geometry-shell-junction}}.
We restrict our attention to solutions in which the shell
lies behind the black hole horizon.

In this sense, PETS provide a class of black hole states that differ from the TFD state while sharing the same classical exterior geometry, provided that the ADM masses are appropriately matched. Despite their different microscopic structures, these states may be indistinguishable from the TFD state when probed by sufficiently coarse-grained observables, such as single-sided correlation functions of simple operators with sufficiently short time separations, evaluated at leading order in the large-$N$ expansion.

When the two sides of the PETS have different temperatures, the entanglement entropy cannot saturate the thermal entropy on at least one side. In this sense, these states are partially entangled. An attractive feature of PETS is that they admit both an explicit construction in the boundary theory and a tractable semiclassical description in the bulk. They therefore provide a natural starting point for exploring the return probability of black hole states beyond the TFD state.

\subsection{Return probability of PETS}
\label{sec:pets-return-probability}
The quantity we are interested in is the return probability of the PETS under Lorentzian time evolution. It is given by
\begin{equation}
    \begin{gathered}
    \displaystyle P(t_L,t_R)=
    \frac{|\bra{\Psi}e^{-iH_Lt_L-iH_Rt_R}\ket{\Psi}|^2}
         {Z_{\mathcal O}(\beta_L,\beta_R)^2}
    =\frac{|Z_{\mathcal{O}}(\beta_L+it_L,\beta_R+it_R)|^2}
          {Z_{\mathcal O}(\beta_L,\beta_R)^2}.
    \end{gathered}
\label{eq:pets-return-overlap}
\end{equation}
The square root of this return probability was also considered in~\cite{deBoer:MaximumIgnorance:2023}.

For comparison, we distinguish three related quantities.
Using
\begin{equation}
Z_{\mathcal O}(a,b)
=
\Tr\left(e^{-aH}\mathcal O e^{-bH}\mathcal O^\dagger\right),
    \label{eq:pets-two-interval-trace}
\end{equation}
we have
\begin{flalign}
&\text{Euclidean thermal correlator:}\quad &
G_E(\tau)
&=
\frac{1}{Z(\beta)}
\Tr\left(
e^{-(\beta-\tau)H}\mathcal O
e^{-\tau H}\mathcal O^\dagger
\right)
\nonumber &&\\
&&&=
\frac{Z_{\mathcal O}(\beta-\tau,\tau)}{Z(\beta)},
\label{eq:euclidean-thermal-correlator}&&\\[6pt]
&\text{Real-time thermal correlator:}\quad &
G^>(t)
&=
\frac{1}{Z(\beta)}
\Tr\left(e^{-\beta H}\mathcal O(t)\mathcal O^\dagger\right)
\nonumber &&\\
&&&=
\frac{Z_{\mathcal O}(\beta-it,it)}{Z(\beta)},
\label{eq:real-time-thermal-correlator}&&\\[6pt]
&\text{PETS return amplitude:}\quad &
\langle\Psi|\Psi(t_L,t_R)\rangle
&=
\Tr\left(
e^{-(\beta_L+it_L)H}\mathcal O
e^{-(\beta_R+it_R)H}\mathcal O^\dagger
\right)
\nonumber &&\\
&&&=
Z_{\mathcal O}(\beta_L+it_L,\beta_R+it_R).
\label{eq:pets-return-trace}&&
\end{flalign}

We now proceed to compute $P(t_L,t_R)$ using different methods.
In JT gravity, the ramp can be obtained by directly evaluating
the gravitational path integral. More interestingly, the ramp
also admits a saddle-point description in higher dimensions,
with the time dependence arising from the associated zero modes.
This construction builds on the observation by
Stanford and Yang~\cite{Stanford:Yang:HandleDisk:2026} that the Saad wormhole~\cite{Saad:LateTime:2019}
can be realized as a classical solution beyond JT gravity
by gluing appropriately matched horizon defects through
a double-cone geometry.

\section{Boundary predictions from RMT and ETH}
\label{sec:boundary-analysis}

Before proceeding to the bulk calculation, we first examine the
return probability from the boundary perspective. We assume that the energy spectrum exhibits universal
RMT correlations and adopt a generalized ETH ansatz
for the heavy operator~\cite{Sasieta:HeavyOperators:2022},
\begin{equation}
    \mathcal O_{mn}
    =\langle E_m|\mathcal O|E_n\rangle
    =f(E_m,E_n)R_{mn},
    \label{eq:eth-operator-matrix-elements}
\end{equation}
where the
$R_{mn}$ are taken to be independent Gaussian variables, thereby neglecting connected higher-order ETH correlations~\cite{Foini:Kurchan:ETH:2019,Jafferis:2022wez}. These inputs are used only in the boundary analysis.
The bulk calculation is performed independently using
the gravitational path integral.

The exact return probability can be expressed in the energy basis as
\begin{equation}
    P(t_L,t_R)
    =
   \frac{1}{Z_{\mathcal O}(\beta_L,\beta_R)^2}
    \abs{
    \sum_{m,n}
    e^{-(\beta_L+it_L)E_m-(\beta_R+it_R)E_n}
    |\mathcal O_{mn}
    \bigr|^2}^2.
    \label{eq:return-probability}
\end{equation}

In the continuum approximation, we have
\begin{equation}
\begin{aligned}
P(t_L,t_R)
 &\approx \int dE_{m}\,dE_{n}\,dE_{m'}\,dE_{n'}\\
 &\quad\times e^{-\beta_L(E_{m}+E_{m'})-\beta_R(E_{n}+E_{n'})}
   e^{-it_L(E_{m}-E_{m'})-it_R(E_{n}-E_{n'})}\\
 &\quad\times
 \overline{\frac{\rho(E_{m})\rho(E_{n})\rho(E_{m'})\rho(E_{n'})
                    |\mathcal{O}_{mn}|^2|\mathcal{O}_{m'n'}|^2}{Z_{\mathcal{O}}(\beta_L,\beta_R)^2}}.
\end{aligned}
\label{eq:return-full}
\end{equation}

For notational simplicity, we use $\rho(E)$ to denote
the averaged density of states below. We focus on three contributions
of different physical origins.
\begin{equation}
\begin{aligned}
 &\overline{\rho(E_{m})\rho(E_{n})\rho(E_{m'})\rho(E_{n'})\,|\mathcal{O}_{mn}|^2|\mathcal{O}_{m'n'}|^2}\\
 &\quad=|f(E_{m},E_{n})|^2|f(E_{m'},E_{n'})|^2
       \underbrace{\rho(E_{m})\rho(E_{n})\rho(E_{m'})\rho(E_{n'})}_{\text{Disconnected spectral densities}}\\
 &\qquad+|f(E_{m},E_{n})|^2|f(E_{m'},E_{n'})|^2
       \underbrace{\rho_{0,2}(E_{m},E_{m'})\rho_{0,2}(E_{n},E_{n'})}_{\text{spectral pairing}}\\
 &\qquad+|f(E_{m},E_{n})|^4\,\overline{\rho(E_{m})\rho(E_{n})}\,
       \underbrace{\delta(E_{m}-E_{m'})\delta(E_{n}-E_{n'})}_{\text{ETH fluctuations}}+\cdots.
\end{aligned}
\label{eq:return-weights}
\end{equation}

\paragraph{The decay from the smooth density of states.}\label{par:boundary-disconnected}

The first arises from the smooth, disconnected spectral densities,
\begin{equation}
\begin{aligned}
    P(t_L,t_R)\big|_{\mathrm{disc}}
    \simeq
    \frac{1}{Z_{\mathcal O}(\beta_L,\beta_R)^2}
    \bigg|
    \int dE_{m}\,dE_{n}\,
    &\rho(E_{m})\rho(E_{n})
    \\
    &\times
    e^{-(\beta_L+it_L)E_{m}-(\beta_R+it_R)E_{n}}
    |f(E_{m},E_{n})|^2
    \bigg|^2.
\end{aligned}
\label{eq:return-disc}
\end{equation}
This contribution describes the decay resulting from
destructive interference between different energy components
of the initial state. Its detailed time dependence is
determined by the smooth spectral densities, the operator
envelope, and the choice of energy windows, rather than
by universal spectral correlations. For instance, in JT gravity, this contribution decays as
$|t_Lt_R|^{-3}$ at late times, as shown in \eqnref{eq:jt-disk-late-time-probability}.

\paragraph{The ramp from spectral correlations.}\label{par:boundary-spectral-correlations}

The second arises from connected spectral correlations,
\begin{equation}
    \rho_{0,2}(E_{m},E_{m'})\rho_{0,2}(E_{n},E_{n'}),
    \label{eq:direct-two-level-pairing}
\end{equation}
where $\rho_{0,2}$ denotes the connected two-level spectral
correlation function. The leading ramp contribution is
governed by its universal non-oscillatory singular part~\cite{Saad:2019lba,Cotler:2016fpe},
\begin{equation}
    \rho_{0,2}\left(E+\frac{\omega}{2},E-\frac{\omega}{2}\right)
    \simeq -\frac{1}{2\pi^2\omega^2}.
\end{equation}

Here, we assume that $f(E_m,E_n)$ varies slowly in each
of its energy arguments over the energy scales relevant
to the ramp.\footnote{This is a natural assumption, since
the variation of a typical ETH envelope is governed
by physical energy scales, whereas the inverse
evolution times in the ramp regime considered here
are exponentially small in the entropy.} For sufficiently late times before the plateau, we obtain
\begin{equation}
    P(t_L,t_R)\big|_{\mathrm{ramp}}
    \simeq
    \frac{|t_Lt_R|}{(2\pi)^2Z_{\mathcal O}(\beta_L,\beta_R)^2}
    \int dE_{m}\,dE_{n}\,
    e^{-2\beta_LE_{m}-2\beta_RE_{n}}
    |f(E_{m},E_{n})|^4.
    \label{eq:return-direct}
\end{equation}
Thus, the two spectral correlations produce two linear
time (ramp) factors.

\paragraph{The constant contribution from ETH fluctuations.}\label{par:boundary-operator-statistics}

The third contribution arises from the direct Gaussian
contraction of the ETH random variables. The energy labels
are identified between the amplitude and its complex
conjugate, so the time-dependent phases cancel:
\begin{equation}
\begin{aligned}
    P(t_L,t_R)\big|_{\mathrm{ETH}}
    &\simeq
    \frac{1}{Z_{\mathcal O}(\beta_L,\beta_R)^2}
    \int dE_{m}\,dE_{n}\,
    \rho(E_{m})\rho(E_{n})
    e^{-2\beta_LE_{m}-2\beta_RE_{n}}
    |f(E_{m},E_{n})|^4.
\end{aligned}
    \label{eq:return-eth}
\end{equation}

This contribution is independent of the evolution times
and does not require the nontrivial spectral correlations
responsible for the ramp. It reflects the statistical
fluctuations of the operator matrix elements and is
analogous to the typical squared overlap of random states. In gravity, this contribution could be realized by a Euclidean
wormhole; see~\cite{Sasieta:HeavyOperators:2022, Balasubramanian:ShellMicrostates:2024}.

We omit mixed contributions, such as $\rho_{0,2}(E_{m},E_{m'})\rho(E_{n})\rho(E_{n'})$, which involve only one connected spectral pair and do not contribute to the bilinear ramp considered here.

In this work, we focus on the time regime
$t_{\mathrm{dip}}\ll t\ll t_{\mathrm{H}}\sim e^S$,
with this condition imposed on both $t_L$ and $t_R$. Here, the dip time characterizes the
crossover between the disconnected and ramp contributions.
While the dip time is generally model dependent, in JT
 $t_{\mathrm{dip}}\sim e^{S/2}$. In the remainder of the main text, unless otherwise stated, the return probability refers only to the ramp contribution $P(t_L,t_R)\big|_{\mathrm{ramp}}$.

\section{The ramp from the JT gravity path integral}
\label{sec:jt-path-integral}
\label{JT-path-integral}

In this section, we compute the ramp contribution
$P(t_L,t_R)\big|_{\mathrm{ramp}}$ to the return probability
directly from the JT gravity path integral.
The calculation of the decay contribution
$P(t_L,t_R)\big|_{\mathrm{disc}}$ is presented in
Appendix~\ref{sec:jt-disk}, where we also briefly review
JT gravity coupled to matter.

We first review the geometric origin of the ramp in
pure JT gravity and then discuss Saad's calculation
of the ramp in the thermal two-point function.
The latter provides the framework for our subsequent
calculation of the PETS ramp.

\subsection{The double trumpet and the spectral form factor}
\label{sec:jt-topology-change}

The ramp arises from statistical correlations between energy levels, which are naturally encoded in correlations between partition functions. In gravity, computing spectral correlations requires considering path integrals with multiple asymptotic boundaries. In JT gravity, these path integrals are particularly tractable, as they can largely be reduced to integrals over moduli space. In this section, we briefly review the moduli space degrees of freedom in JT gravity by considering partition functions associated with different bulk topologies.

Saad, Shenker, and Stanford~\cite{Saad:2019lba} established a precise correspondence between JT gravity and a random matrix model. Specifically, the multi-boundary partition functions computed from the JT gravity path integral agree with the corresponding ensemble averages in the matrix model order by order in the genus expansion. In other words, the spectral statistics of JT gravity are governed by RMT statistics. This correspondence can be expressed as
\begin{equation}
  \left\langle \prod_{i=1}^{n} \Tr\!\left(e^{-\beta_i H}\right) \right\rangle_{\mathrm{conn}}
  \sim \sum_{g=0}^{\infty} e^{S_0(2-2g-n)}\,Z_{g,n}(\beta_1,\ldots,\beta_n).
  \label{eq:jt-genus-expansion}
\end{equation}

The evaluation of \(Z_{g,n}(\beta_1,\ldots,\beta_n)\) on the right-hand side requires a proper treatment of the integral over moduli space. This is discussed in detail in~\cite{Saad:2019lba}.

\begin{figure}[htbp]
    \centering
    \includegraphics[width=.42\linewidth]{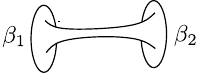}
    \caption{The JT double trumpet, with boundary lengths \(\beta_1\) on the left and \(\beta_2\) on the right. Cutting along the closed geodesic of length \(b\) gives the two trumpets in \eqnref{eq:double-trumpet}.}
    \label{fig:double-trumpet}
\end{figure}

Of particular relevance to our purposes is the double trumpet (\figref{fig:double-trumpet}), whose moduli space is relatively simple, involving only the geodesic length and the relative twist,
\begin{equation}
  \begin{aligned}
    Z_{0,2}(\beta_1,\beta_2)
    &= \int_0^\infty \mathrm{d}b \int_0^b \mathrm{d}\tau\,
       Z^{\mathrm{tr}}(\beta_1,b)\,
       Z^{\mathrm{tr}}(\beta_2,b) \\
    &= \int_0^\infty b\,\mathrm{d}b\,
       Z^{\mathrm{tr}}(\beta_1,b)\,
       Z^{\mathrm{tr}}(\beta_2,b)
     = \frac{\sqrt{\beta_1\beta_2}}{2\pi(\beta_1+\beta_2)},
  \end{aligned}
  \label{eq:double-trumpet}
\end{equation}
where the trumpet partition function is given by~\cite{Saad:2019lba}
\begin{equation}
\begin{aligned}
    Z^{\mathrm{tr}}(\beta,b)
    &=
    \int_{\mathrm{Diff}(S^1)/U(1)} [Df]\,
    \exp\left[
        C\int_0^\beta d\tau
        \left\{e^{\frac{b}{\beta}f(\tau)},\tau\right\}
    \right]
    \\
    &=
    \sqrt{\frac{C}{2\pi\beta}}\,
    \exp\left(-\frac{Cb^2}{2\beta}\right).
\end{aligned}
\label{eq:trumpet}
\end{equation}

Upon analytic continuation,
\begin{equation}
    \beta_1=\beta+it,\qquad \beta_2=\beta-it,
\label{eq:double-trumpet-continuation}
\end{equation}
the double-trumpet amplitude exhibits a linear ramp,
\begin{equation}
    Z_{0,2}(\beta+it,\beta-it)
    =\frac{\sqrt{\beta^2+t^2}}{4\pi\beta}
    \simeq\frac{|t|}{4\pi\beta},
    \qquad |t|\gg\beta.
\label{eq:double-trumpet-ramp}
\end{equation}
Taking the inverse Fourier transform, we obtain the leading
singular contribution to the thermally weighted spectral
correlation function,
\begin{equation}
    \int_{-\infty}^{\infty}\frac{\mathrm{d}t}{2\pi}\,
    e^{it\omega}Z_{0,2}(\beta+it,\beta-it)
    \simeq -\frac{1}{4\pi^2\beta}
    \frac{1}{\omega^2},
\label{eq:thermal-spectral-correlation}
\end{equation}
where $\omega=E_1-E_2$. The ramp thus encodes the universal
spectral correlations associated with level repulsion
at energy separations larger than the mean level spacing
but small on macroscopic energy scales.

\subsection{Matter insertions and the sum over geodesics}
\label{sec:jt-matter-insertions}

We now consider how the geometric mechanism discussed
above extends to observables involving matter insertions.
As a preparation for the PETS calculation, we first
review the simpler case of the thermal two-point
function~\cite{Saad:LateTime:2019}.

For our purposes, it suffices to consider the operator dual to the bulk free scalar field, as in Appendix~\ref{sec:jt-disk}.\footnote{Matter loops in JT gravity can lead to divergences
in the small-$b$ region of the double trumpet~\cite{Jafferis:2022wez}.
Following Saad~\cite{Saad:LateTime:2019}, we neglect matter
loops and expect the leading ramp contribution, which is
dominated by large geodesic cycles, to be insensitive to
the regularization of this region.}
On a fixed geometry, the free scalar propagator satisfies
\begin{equation}
    (-\nabla_g^2+m^2)G_g(X_1,X_2)=\delta_g(X_1,X_2).
\label{eq:scalar-green-function}
\end{equation}
Since the geometries are quotients of the hyperbolic disk,
the propagator can be obtained by the method of images.
Taking the boundary limit, we obtain
\begin{equation}
\begin{aligned}
    \left\langle
    \mathcal{O}(x_1)\mathcal{O}(x_2)
    \right\rangle_g
    &=
    \lim_{\epsilon\to 0}
    \epsilon^{-2\Delta}
    G_g(X_1,X_2) \\
    &=
    \sum_{\gamma:x_1\to x_2}
    e^{-\Delta\ell_\gamma},
\end{aligned}
\label{eq:fixed-geometry-geodesic-sum}
\end{equation}
where $G_g(X_1,X_2)$ is the bulk propagator of the scalar
field dual to $\mathcal{O}$, $X_i$ are the bulk points on
the regulated boundary approaching $x_i$, and $\ell_\gamma$
is the renormalized geodesic length.

Hence, the boundary two-point function in JT gravity can be
expressed as a sum over geodesics and an integral over geometries,
\begin{equation}
    \left\langle
    \mathcal{O}(x_1)\mathcal{O}(x_2)
    \right\rangle
    =
    \int [Dg]\,e^{-I_{\mathrm{JT}}[g]}
    \sum_{\gamma:x_1\to x_2}
    e^{-\Delta\ell_\gamma}.
\label{eq:jt-two-point-geodesic-sum}
\end{equation}

\begin{figure}[htbp]
    \centering
    \includegraphics[width=.44\linewidth]{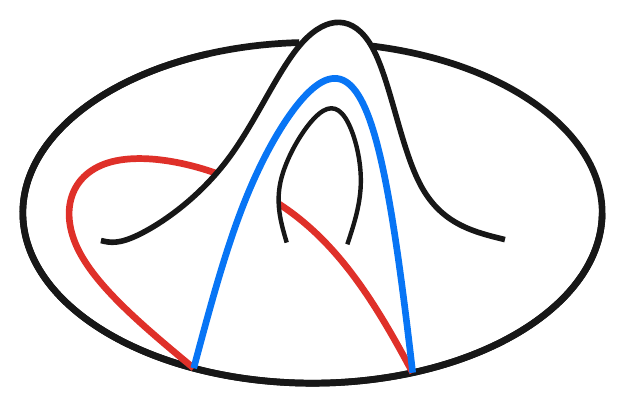}
    \caption{Two boundary-anchored geodesics on a disk with one handle. The red and blue paths share their endpoints and belong to distinct homotopy classes.}
    \label{fig:geodesic-classes}
\end{figure}

Compared with pure JT gravity, a new complication arises,
as pointed out by Saad~\cite{Saad:LateTime:2019}.
On a geometry with nontrivial topology, such as the
handle disk, geodesics connecting the same boundary points
may belong to distinct homotopy classes
(see \figref{fig:geodesic-classes}).
One must therefore sum over geodesic homotopy classes
in addition to integrating over moduli space.
Saad developed an elegant way to combine these two operations.
Before turning to our own calculation, we review his treatment
of the handle disk and reformulate it from our own perspective.

\subsection{The handle disk and the ramp in the two-point function}
\label{sec:geodesic-unfolding}

For the thermal two-point function, the gravitational
path integral involves a single asymptotic boundary
with two operator insertions. While the disk contribution
decays at late times, the first higher-genus correction
comes from the handle-disk geometry.

Saad~\cite{Saad:LateTime:2019} showed that the leading
ramp arises from simple non-separating geodesics connecting
the two insertions on this geometry. As argued in Appendix~B
of~\cite{Saad:LateTime:2019}, the remaining geodesics give decaying
contributions at late times.
We briefly review this calculation, emphasizing the
geometric aspects that will be relevant to the PETS ramp.

We now explain how the sum over geodesics simplifies the
moduli-space integral.
We denote this genus-one contribution to the unnormalized two-point function by $\langle\mathcal{O}(\beta_2)\mathcal{O}(0)\rangle_{\beta_1+\beta_2}^{\mathrm{ramp}}$, where $\beta_1,\beta_2$ are the Euclidean lengths between the two insertions.

\begin{figure}
    \centering
    \includegraphics[width=0.7\linewidth]{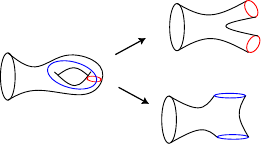}
    \caption{Cutting the handle disk along the red or blue curve gives the upper or lower pair of pants, respectively. The two decompositions can assign different Fenchel--Nielsen coordinates to the same geometry.}\label{fig:handle-pants-decompositions}
\end{figure}

\paragraph{Geodesic sums and moduli-space unfolding.}\label{par:handle-disk-unfolding}

There are two difficulties in evaluating the handle-disk contribution to the two-point function.

First, a naive integration over the full range of the
Fenchel--Nielsen coordinates leads to overcounting of
geometries. As illustrated in
\figref{fig:handle-pants-decompositions},
there are different pants decompositions of the handle disk.
The red and blue decompositions with the same gluing parameters
can yield equivalent geometries, while the geometry constructed
using the blue decomposition generally has different coordinates
when expressed in the red coordinate system.
Schematically, we may write
\begin{equation}
    (b_1,\tau_1)_{\rm red}
    \sim
    (b_1,\tau_1)_{\rm blue}
    \sim
    (b_2,\tau_2)_{\rm red},
\label{eq:pants-decomposition-equivalence}
\end{equation}
where $\sim$ denotes equivalence in the moduli space.

Second, for each geometry, we need to sum over geodesics
in different homotopy classes, as illustrated in
\figref{fig:geodesic-classes}.
There are infinitely many such classes, since a geodesic
can wind around the handle arbitrarily many times.

Therefore, to avoid overcounting geometries while correctly
counting distinct geodesic homotopy classes, we need to
integrate over the moduli space and simultaneously sum
over geodesics on each geometry,
\begin{equation}
    \langle\mathcal{O}(\beta_2)\mathcal{O}(0)\rangle_{\beta_1+\beta_2}^{\mathrm{ramp}} = e^{-S_0}
    \int_{\mathcal{F}} \mathrm{d}\mu(X)
    \sum_{\gamma\in\mathcal{C}}
    e^{-\Delta\ell_\gamma(X)},
\label{eq:geodesic-sum-fundamental-domain}
\end{equation}
where $\mathcal{F}$ is a fundamental domain representing
the moduli space $\mathcal{M}$, and $\mathcal{C}$ denotes
the set of homotopy classes of simple non-separating
geodesics with the prescribed boundary endpoints.
The Schwarzian boundary integral at fixed $\beta_1,\beta_2$ and the gluing to the bulk are implicit here. We unfold the bulk integral at fixed boundary and gluing data.

Let us now examine the relation between these two structures.
The moduli space is obtained by quotienting Teichm\"uller space
$\mathcal{T}$ by the mapping class group $G$, namely,
\begin{equation}
    \mathcal{M}=\mathcal{T}/G.
\label{eq:moduli-space-quotient}
\end{equation}

\begin{figure}[h]
    \centering
    \includegraphics[width=1.0\linewidth]{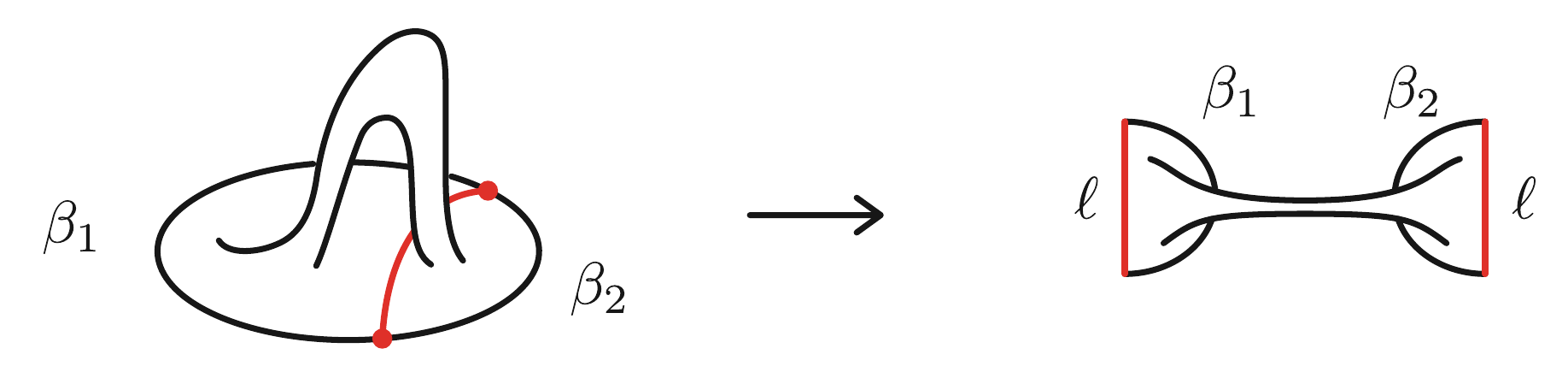}
    \caption{Cutting the handle disk along the reference geodesic yields
an annulus. The Dehn twists around its core cycle exhaust
the mapping classes preserving the reference geodesic.}\label{fig:01-handled-disk-cut}
\end{figure}

On the handle disk, different homotopy classes of simple
non-separating geodesics connecting the same two boundary points
are related by the action of $G$. However, group elements that
preserve a given geodesic class should not be counted separately.
Choose a reference geodesic $\gamma_0$ (for example, the red geodesic in \figref{fig:01-handled-disk-cut}) and define its
stabilizer subgroup
\begin{equation}
    H =
    \mathrm{Stab}_G(\gamma_0)
    =
    \{g\in G \mid g\gamma_0=\gamma_0\}.
\label{eq:geodesic-stabilizer}
\end{equation}
The set of such geodesic classes can then be identified with
the coset space
\begin{equation}
    \mathcal{C} \simeq G/H.
\label{eq:geodesic-orbit-cosets}
\end{equation}

Using the transformation property of the geodesic length,
\begin{equation}
    \ell_{g\gamma_0}(X)
    =
    \ell_{\gamma_0}(g^{-1}X),
\label{eq:geodesic-length-equivariance}
\end{equation}
and the invariance of the measure under $G$, we obtain
\begin{equation}
    \begin{aligned}
    \langle\mathcal{O}(\beta_2)\mathcal{O}(0)\rangle_{\beta_1+\beta_2}^{\mathrm{ramp}}
    &= e^{-S_0}
    \sum_{gH\in G/H}
    \int_{\mathcal{F}}
    \mathrm{d}\mu(X)\,
    e^{-\Delta\ell_{\gamma_0}(g^{-1}X)}
    \\
    &= e^{-S_0}
    \sum_{gH\in G/H}
    \int_{g^{-1}\mathcal{F}}
    \mathrm{d}\mu(X)\,
    e^{-\Delta\ell_{\gamma_0}(X)}
    \\
    &= e^{-S_0}
    \int_{\mathcal{T}/H}
    \mathrm{d}\mu(X)\,
    e^{-\Delta\ell_{\gamma_0}(X)}.
    \end{aligned}
    \label{eq:geodesic-unfolding}
\end{equation}
In the last step, we have used the fact that the translated
fundamental domains $g^{-1}\mathcal{F}$, with one representative
chosen from each coset in $G/H$, collectively form a fundamental
domain for the action of $H$ on $\mathcal{T}$, up to sets of
measure zero.

Thus, the sum over different geodesic homotopy classes can be
absorbed into an enlargement of the integration domain from
$\mathcal{T}/G$ to $\mathcal{T}/H$, as schematically expressed by
\begin{equation}
    \underbrace{\mathcal{T}/G}_{\text{moduli space}}
    \times
    \underbrace{G/H}_{\text{geodesic classes}}
    \sim
    \mathcal{T}/H.
\label{eq:unfolded-moduli-space}
\end{equation}
We can therefore perform the integral over the enlarged domain,
keeping only a single reference geodesic in the integrand.

It remains to identify the subgroup $H$. Cutting the surface
along $\gamma_0$ produces an annulus (see \mbox{\figref{fig:01-handled-disk-cut}}), whose core curve defines
a cycle $c$ on the original surface. With the boundary markings
fixed, any element of $H$ admits a representative that fixes
$\gamma_0$ pointwise. Since the mapping class group of the
annulus relative to its boundary is generated by a Dehn twist
around its core curve, we have
\begin{equation}
    H = \langle D_c\rangle \simeq \mathbb{Z}.
\label{eq:handle-disk-stabilizer}
\end{equation}

Choosing Fenchel--Nielsen coordinates adapted to $c$,
with length $b$ and twist $\tau$, the Dehn twist acts as
\begin{equation}
    D_c:\quad (b,\tau)\mapsto(b,\tau+b).
\label{eq:dehn-twist-action}
\end{equation}
Consequently, a fundamental domain of $H$, representing
the unfolded integration domain $\mathcal{T}/H$, is given by
\begin{equation}
    0<b<\infty,\qquad 0\leq\tau<b.
\label{eq:handle-disk-twist-domain}
\end{equation}

The Weil--Petersson measure associated with this cycle is
$\mathrm{d}b\,\mathrm{d}\tau$.
Moreover, since $\gamma_0$ does not intersect $c$, its length
is independent of the twist $\tau$.
Holding the remaining integration data implicit, we therefore
obtain
\begin{equation}
    \begin{aligned}
    \langle\mathcal{O}(\beta_2)\mathcal{O}(0)\rangle_{\beta_1+\beta_2}^{\mathrm{ramp}}
    &= e^{-S_0}
    \int_0^\infty \mathrm{d}b
    \int_0^b \mathrm{d}\tau
    \int \mathrm{d}\nu_b\,
    e^{-\Delta\ell_{\gamma_0}}
    \\
    &= e^{-S_0}
    \int_0^\infty b\,\mathrm{d}b
    \int \mathrm{d}\nu_b\,
    e^{-\Delta\ell_{\gamma_0}},
    \end{aligned}
\label{eq:handle-disk-twist-integral}
\end{equation}
where $\mathrm{d}\nu_b$ denotes the remaining boundary
and gluing integrations. This explains why the complicated fundamental domain of
the mapping class group can be replaced by the simple
integration measure $b\,\mathrm{d}b$ once the relevant
geodesic classes are summed over.

\paragraph{The twist zero mode and the linear ramp.}\label{par:handle-disk-linear-ramp}

It remains to evaluate the integral over $\mathrm{d}\nu_b$ in \eqnref{eq:handle-disk-twist-integral} at fixed $b$. Following
Saad~\cite{Saad:LateTime:2019}, we cut the handle disk
along the reference geodesic $\gamma_0$ and the closed
geodesic $c$, obtaining two trumpets with additional
geodesic boundary segments of renormalized length $\ell$.

Gluing the corresponding trumpet
wavefunctions, derived in Appendix~\ref{app:JT}, gives
\begin{equation}
    \langle\mathcal{O}(\beta_2)\mathcal{O}(0)
    \rangle_{\beta_1+\beta_2}^{\mathrm{ramp}}
    =
    e^{-S_0}
    \int_0^\infty b\,\mathrm{d}b
    \int_{-\infty}^{\infty} e^\ell\,\mathrm{d}\ell\,
    \psi^{\mathrm{tr}}_{\beta_1}(\ell,b)
    \psi^{\mathrm{tr}}_{\beta_2}(\ell,b)
    e^{-\Delta\ell}.
    \label{eq:handle-disk-trumpet-gluing}
\end{equation}

Inserting the energy representation of the trumpet
wavefunctions, we first perform the $\ell$ integral
using the relation~\cite{Yang:2018gdb}
\begin{equation}
    |\mathcal{O}_{mn}|^2
    =
    e^{-S_0}\int_{-\infty}^{\infty}e^\ell\,d\ell\,
    \psi_{E_m}(\ell)\psi_{E_n}(\ell)e^{-\Delta\ell}.
    \label{eq:operator-matrix-element-length-integral}
\end{equation}
The remaining $b$ integral is precisely the double-trumpet
gluing integral in the energy representation.
The handle-disk contribution can therefore be written as
\begin{equation}
\begin{aligned}
    &\langle\mathcal{O}(\beta_2)\mathcal{O}(0)
    \rangle_{\beta_1+\beta_2}^{\mathrm{ramp}}
    \\
    &=
    \int_0^\infty dE_m\,dE_n\,
    e^{-\beta_1 E_m-\beta_2 E_n}
    \rho_{0,2}(E_m,E_n)|\mathcal{O}_{mn}|^2,
\end{aligned}
\end{equation}
where $\rho_{0,2}(E_m,E_n)$ is the connected spectral
correlation kernel obtained from the double trumpet.

Upon analytic continuation $\beta_{1,2}=\beta/2\pm it$,
using the leading singular part of the spectral
correlation function and the smoothness of the
operator matrix-element envelope, we obtain
\begin{equation}
    \bigl\langle
    \mathcal{O}(\tfrac{\beta}{2}-it)\mathcal{O}(0)
    \bigr\rangle_\beta^{\mathrm{ramp}}
    \simeq
    \frac{|t|}{2\pi}
    \int_0^\infty \mathrm{d}E_m\,
    e^{-\beta E_m}
    |\mathcal{O}_{mm}|^2.
    \label{eq:handle-disk-ramp}
\end{equation}
This reproduces Saad's result.

\subsection{The genus-one cylinder and the PETS ramp}
\label{sec:jt-pets-ramp}

We now apply Saad's method to the PETS return probability,
aiming to reproduce the bilinear ramp proportional to
$|t_Lt_R|$.
The quantity of interest is
\begin{equation}
    Z_{\mathcal{O}}(\beta_L+it_L,\beta_R+it_R)
    Z_{\mathcal{O}}(\beta_L-it_L,\beta_R-it_R),
\end{equation}
which is obtained by analytic continuation of a Euclidean
path integral with two asymptotic boundaries, each with
two operator insertions.

For free matter fields, the corresponding unnormalized
four-point function can be expressed as
\begin{equation}
\begin{aligned}
    &\left\langle
    \mathcal{O}(x_1)\mathcal{O}(x_2)
    \mathcal{O}(x_3)\mathcal{O}(x_4)
    \right\rangle
    \\
    &=
    \int [Dg]\,e^{-I_{\mathrm{JT}}[g]}
    \sum_{(ij)(kl)}
    \sum_{\substack{\gamma:x_i\to x_j\\
                    \gamma':x_k\to x_l}}
    e^{-\Delta(\ell_\gamma+\ell_{\gamma'})},
\end{aligned}
\label{eq:jt-four-point-geodesic-pairings}
\end{equation}
where the sum over $(ij)(kl)$ runs over the three possible
Wick contractions. The problem thus reduces to a sum
over bulk topologies and an integral over geometries
with pairs of geodesic insertions.
To isolate the bilinear ramp, we first identify
the relevant bulk topology and then the corresponding
geodesic configurations. We focus on the Wick contraction in which the two
geodesics connect operator insertions on their respective
asymptotic boundaries.
The contractions connecting different boundaries
can give rise to contributions associated with ETH
fluctuations rather than the bilinear ramp.
Throughout this calculation, we consider generic
unequal times $t_L$ and $t_R$, both lying in the ramp
regime but sufficiently separated from each other.

Recall that the boundary analysis, \eqnref{eq:return-direct}, suggests an Euler
characteristic of $\chi=-2$ for the ramp contribution.
There are only three possible topologies:
two disconnected handle disks, a disk together with a
genus-two disk, and a connected genus-one cylinder.
Unlike in Saad's two-point function, where forward and
backward time evolution probes differences between nearby
energy levels, the time evolution along each of our
boundaries involves only sums of energies. Neither of the
two disconnected geometries can therefore account for the
ramp,\footnote{Stanford and Yang~\cite{Stanford:Yang:HandleDisk:2026} suggested considering the
absolute square of Saad's two-point function. In this case,
both a pair of disconnected handle disks and a connected
genus-one cylinder contribute to the ramp.} leaving the genus-one cylinder
as the remaining candidate.\footnote{We expect the
contributions from higher-genus geometries to be
subleading in the regime considered here.
Although higher-genus contributions may be enhanced
by powers of time~\cite{Saad:2022kfe}, as is known from the spectral form
factor in pure JT gravity, such enhancements are
expected to be insufficient to compensate for the
topological suppression at times parametrically
smaller than the Heisenberg time $t_H$.
We therefore restrict our attention to the leading
topology contributing to the ramp.}

\begin{figure}[htbp]
    \centering
    \includegraphics[width=1.0\linewidth]{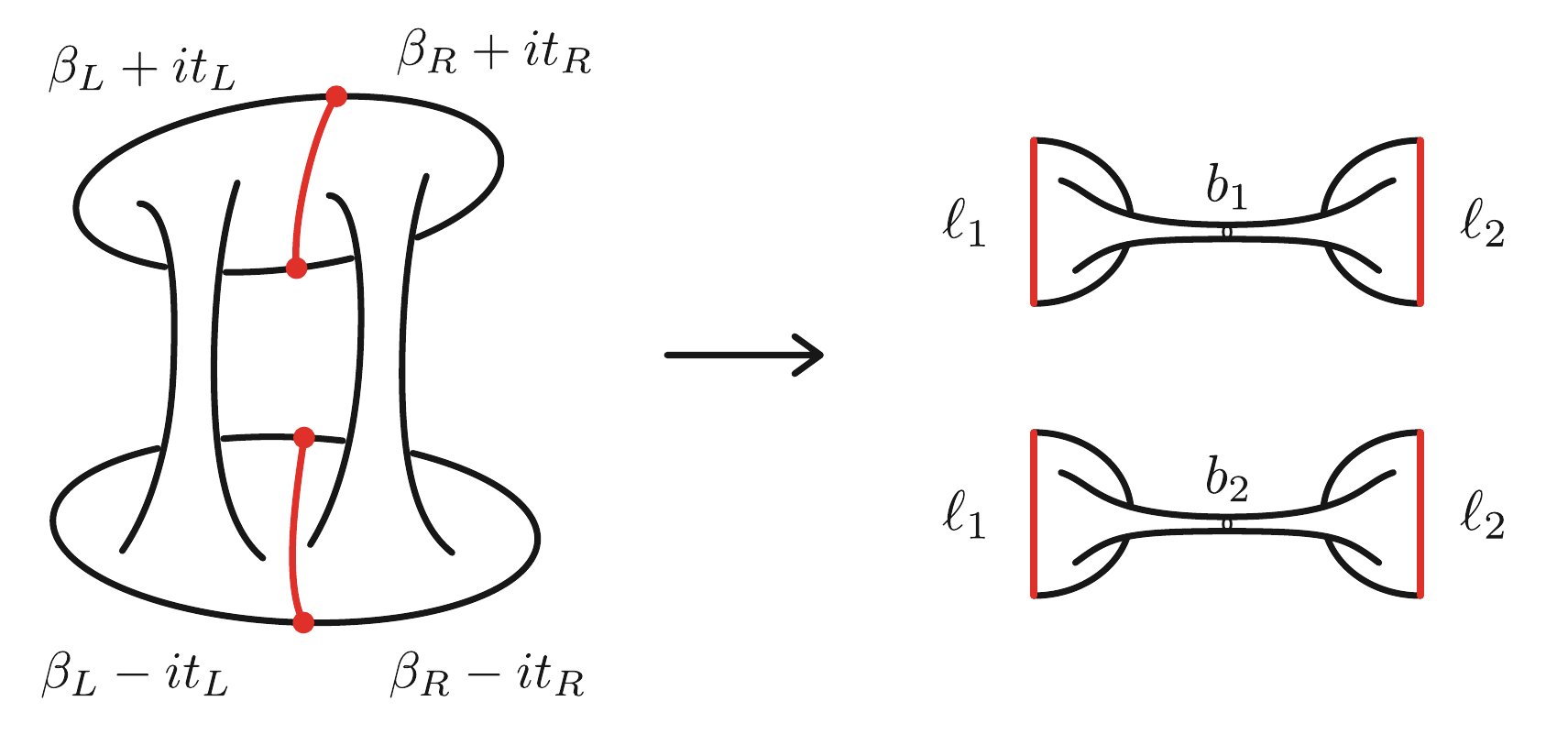}
    \caption{Cutting the genus-one cylinder along the two red
    geodesics gives two annuli, each with cut edges
    of lengths \(\ell_1\) and \(\ell_2\), over which
    we integrate.}\label{fig:02-two-boundary-surface-cut}
\end{figure}

\begin{figure}[hbp]
    \centering
    \includegraphics[width=0.26\linewidth]{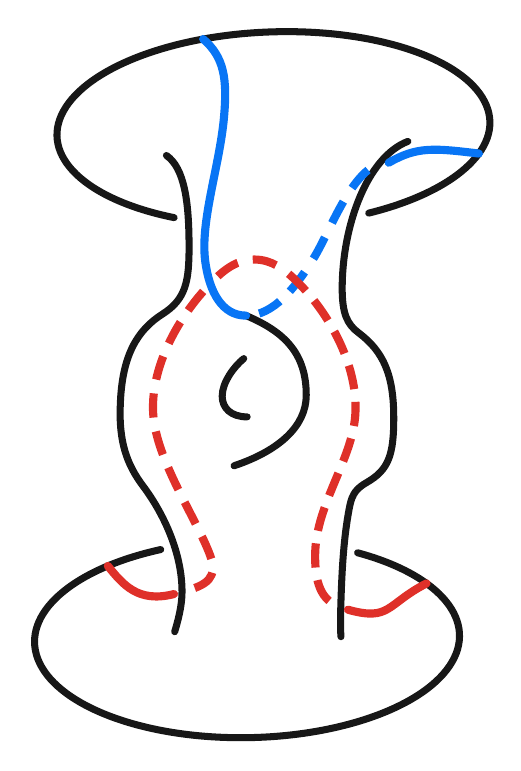}
    \caption{An example of two intersecting geodesics on
the genus-one cylinder. Unlike the non-intersecting
configurations, cutting along these geodesics does not
yield two independent trumpet pairs. Consequently,
the geometric mechanism responsible for the two
independent ramp factors is absent. We expect such configurations to be suppressed
at late times.}\label{fig:05-genus-one-cylinder-intersecting-geodesics}
\end{figure}

As in the handle-disk calculation, we restrict our
attention to simple non-separating geodesics, since
other geodesics are expected to acquire large lengths
at late times and hence give suppressed contributions.
We further require the two geodesics to be mutually
disjoint, as in \mbox{\figref{fig:02-two-boundary-surface-cut}}. Intersecting geodesics do not admit a
decomposition into two annuli
(see \figref{fig:05-genus-one-cylinder-intersecting-geodesics})
and thus lack the geometric mechanism for generating
two independent ramp factors.
We therefore expect the excluded configurations to be
subleading in the ramp regime.

For the class of geodesic pairs considered here,
cutting along the two geodesics yields two annuli,
each analogous to the one obtained in the handle-disk
calculation.
Since the resulting annuli have the same boundary
markings for all pairs in this class, these pairs are
related by the action of the mapping class group $G$.
The unfolding procedure of the preceding subsection
therefore applies.

\begin{samepage}
With the boundary segments and geodesics labeled,
the stabilizer subgroup is now generated by two
independent Dehn twists around the core cycles of
the two annuli,
\begin{equation}
    H=\langle D_{c_1},D_{c_2}\rangle
    \simeq \mathbb{Z}\oplus\mathbb{Z}.
    \label{eq:pets-ramp-stabilizer}
\end{equation}
\end{samepage}\ignorespaces
The sum over geodesic pairs thus replaces the integration
domain $\mathcal{T}/G$ by $\mathcal{T}/H$. The corresponding Fenchel--Nielsen
coordinates satisfy
\begin{equation}
    0<b_i<\infty,
    \qquad 0\leq\tau_i<b_i,
    \qquad i=1,2.
    \label{eq:pets-ramp-length-twist-domain}
\end{equation}
Since neither twist changes the lengths of the reference
geodesics, the two twist integrations reduce the
Weil--Petersson measure to
\begin{equation}
    \prod_{i=1}^{2}\mathrm{d}b_i\,\mathrm{d}\tau_i
    \quad\longrightarrow\quad
    b_1\,\mathrm{d}b_1\,b_2\,\mathrm{d}b_2.
    \label{eq:pets-ramp-gluing-measure}
\end{equation}

Using the decomposition shown in
\figref{fig:02-two-boundary-surface-cut}
and the trumpet wavefunctions in
\eqnref{eq:trumpet-wavefunction},
we glue along the two open geodesics of lengths
$\ell_1$ and $\ell_2$ to obtain
\begin{equation}
\begin{aligned}
     P(t_L,t_R)\big|_{\mathrm{ramp}}&=\frac{\left[
    Z_{\mathcal{O}}(\beta_L+it_L,\beta_R+it_R)
    Z_{\mathcal{O}}(\beta_L-it_L,\beta_R-it_R)
    \right]_{\mathrm{ramp}}}
    {Z_{\mathcal{O}}(\beta_L,\beta_R)^2}
    \\
    &=
    \frac{e^{-2S_0}}{Z_{\mathcal{O}}(\beta_L,\beta_R)^2}
    \int_0^\infty b_1\,\mathrm{d}b_1
    \int_0^\infty b_2\,\mathrm{d}b_2
    \int_{-\infty}^{\infty} e^{\ell_1}\,\mathrm{d}\ell_1
    \int_{-\infty}^{\infty} e^{\ell_2}\,\mathrm{d}\ell_2
    \\
    &\quad\times
    \psi^{\mathrm{tr}}_{\beta_L+it_L}(\ell_1,b_1)
    \psi^{\mathrm{tr}}_{\beta_L-it_L}(\ell_2,b_1)
    \\
    &\quad\times
    \psi^{\mathrm{tr}}_{\beta_R+it_R}(\ell_1,b_2)
    \psi^{\mathrm{tr}}_{\beta_R-it_R}(\ell_2,b_2)
    e^{-\Delta(\ell_1+\ell_2)}.
\end{aligned}
\label{eq:pets-ramp-trumpet-gluing}
\end{equation}

Inserting the energy representation of the trumpet
wavefunctions, we first perform the two length integrals
over $\ell_1$ and $\ell_2$ using
\eqnref{eq:operator-matrix-element-length-integral}.
The two remaining integrals over $b_1$ and $b_2$
independently reproduce the double-trumpet spectral
correlation kernels, giving
\begin{equation}
\begin{aligned}
    P(t_L,t_R)\big|_{\mathrm{ramp}}
    &=
    \frac{1}{Z_{\mathcal O}(\beta_L,\beta_R)^2}
    \int_0^\infty
    \mathrm{d}E_m\,\mathrm{d}E_n\,
    \mathrm{d}E_{m'}\,\mathrm{d}E_{n'}
    \\
    &\quad\times
    e^{-\beta_L(E_m+E_{m'})
       -\beta_R(E_n+E_{n'})}
    \\
    &\quad\times
    e^{-it_L(E_m-E_{m'})
       -it_R(E_n-E_{n'})}
    \\
    &\quad\times
    \rho_{0,2}(E_m,E_{m'})
    \rho_{0,2}(E_n,E_{n'})
    |\mathcal O_{mn}|^2
    |\mathcal O_{m'n'}|^2.
\end{aligned}
\end{equation}
Using the leading singular parts of the two spectral
correlation functions and the smoothness of the
operator matrix-element envelope, we obtain
\begin{equation}
    P(t_L,t_R)\big|_{\mathrm{ramp}}
    \simeq
    \frac{1}{Z_{\mathcal{O}}(\beta_L,\beta_R)^2}
    \frac{|t_Lt_R|}{4\pi^2}
    \int_0^\infty \mathrm{d}E_L\,\mathrm{d}E_R\,
    e^{-2\beta_LE_L-2\beta_RE_R}
    |\mathcal{O}_{E_L,E_R}|^4.
    \label{eq:jt-pets-quadratic-ramp}
\end{equation}
This reproduces the boundary prediction in
\eqnref{eq:return-direct}.
Geometrically, the two linear ramp factors originate
from the two independent twist integrations that
give rise to the two double-trumpet spectral
correlation kernels.

\subsection{Toward an on-shell description}
\label{sec:jt-comments}

The JT path integral reveals a remarkably simple geometric
structure underlying the ramp in matter correlation functions.
After absorbing the sum over geodesic homotopy classes into
an enlarged integration domain~\cite{Saad:LateTime:2019},
one only needs to consider a single topology, with the integral
dominated by a region around a particular value of $b$.
This hints at the possible existence of a semiclassical saddle.

Indeed, Stanford and Yang~\cite{Stanford:Yang:HandleDisk:2026} recently identified the classical
saddle underlying Saad's handle-disk computation.
As they pointed out, their construction can also be generalized
to spherically symmetric geometries in higher dimensions.

\section{The ramp from an on-shell wormhole in three dimensions}
\label{sec:on-shell-wormhole}
Let us briefly review the construction of Stanford and Yang.
Matter backreaction separates the two horizons in the
two-point function geometry. By imposing opposite, purely
Lorentzian periodicities at the two horizons, one obtains
a pair of conical defects. These defects can then be joined
through a double-cone geometry regulated by the usual
$i\epsilon$ prescription, yielding an on-shell Saad wormhole.

Motivated by the on-shell construction of the Saad
wormhole, we compute the ramp in the PETS return probability using
an analogous saddle.
Although the underlying approach is not restricted to
three dimensions, we work explicitly with nonrotating
BTZ black holes joined by spherically symmetric thin shells.

\subsection{The microcanonical saddle-point problem}
\label{sec:microcanonical-variational-problem}

Unlike the preceding JT path integral calculation, the saddle-point
construction requires us to work in the microcanonical ensemble,
as in the original construction of the double cone~\cite{Saad:2018bqo}.
\begin{equation}
\begin{aligned}
    &|Y_{E_L,E_R}(t_L,t_R)|_{ramp}^2
    \\
    &=
    \left|
    \int_{\mathcal{C}}
    \frac{d\beta_L}{2\pi i}
    \frac{d\beta_R}{2\pi i}
    e^{\beta_LE_L+\beta_RE_R
    +\beta_L^2(\Delta E_L)^2
    +\beta_R^2(\Delta E_R)^2}
    \right.
    \\
    &\qquad\left.
    \times Z_{\mathcal{O}}
    (\beta_L+it_L,\beta_R+it_R)
    \right|^2_{ramp}.
\end{aligned}
\label{eq:microcanonical-return-observable}
\end{equation}

We can define the ramp contribution to the return
probability in the microcanonical ensemble as
\begin{equation}
    P^{\mathrm{mc}}(t_L,t_R)\big|_{\mathrm{ramp}}
    \equiv
    \frac{
        |Y_{E_L,E_R}(t_L,t_R)|^2_{\mathrm{ramp}}
    }{
        |Y_{E_L,E_R}(0,0)|^2
    }.
\end{equation}

Here $\Delta E_L$ and $\Delta E_R$ characterize the widths
of the corresponding energy windows. We take these windows
to be sufficiently narrow that the semiclassical geometry
and its on-shell action vary only slightly across each window,
but sufficiently broad compared with the inverse evolution
times, such that
\begin{equation}
    \Delta E_a |t_a| \gg 1,
    \qquad a=L,R.
    \label{eq:microcanonical-window-time-condition}
\end{equation}

We seek a connected bulk geometry with two asymptotic
boundaries, corresponding to the return amplitude and its
complex conjugate. The complex boundary lengths are
$\beta_{a,+}+it_a$ and $\beta_{a,-}-it_a$, respectively,
where $a=L,R$. The four parameters $\beta_{a,\pm}$ are
integrated over independently.

As discussed in \mbox{Sec.~\ref{sec:pets-preparation-geometry}}, the matter can be modeled as
a spherically symmetric thin shell of dust~\cite{Sasieta:HeavyOperators:2022,Bah:Chen:Maldacena:2023}.
The gravitational
action is
\begin{equation}
\begin{aligned}
I[g,X]
={}&-\frac{1}{16\pi G}
\int_{\mathcal{M}} d^3x\,\sqrt{g}(R+2)
\\
&-\frac{1}{8\pi G}
\sum_{\sigma=\pm}
\int_{\partial_\sigma\mathcal{M}}
d^2x\,\sqrt{h}(K-1)
\\
&+ m\sum_{\sigma=\pm}
\int_{\mathcal C_\sigma[X_\sigma]}ds,
\end{aligned}
\label{eq:btz-gravity-shell-action}
\end{equation}
where $\partial_\sigma\mathcal{M}$ denotes the two
asymptotic boundary components, $\mathcal{C}_\sigma$
denotes the corresponding shell trajectories, $m$
is the rest mass of each shell, and $X^\mu_\sigma$ collectively
denotes the embeddings of the two shells.

Including the energy projections in
\eqnref{eq:microcanonical-return-observable}, the
effective action becomes
\begin{equation}
I_{\rm eff}
=
I[g,X]
-
\sum_{a=L,R}\sum_{\sigma=\pm}
\left[
\beta_{a,\sigma}E_a
+\beta_{a,\sigma}^2(\Delta E_a)^2
\right].
\label{eq:microcanonical-effective-action}
\end{equation}
The saddle-point equations are therefore
\begin{equation}
\frac{\delta I_{\rm eff}}{\delta g_{\mu\nu}}=0,
\qquad
\frac{\delta I_{\rm eff}}{\delta X_\sigma^\mu}=0,
\qquad
\frac{\partial I_{\rm eff}}
{\partial\beta_{a,\sigma}}=0.
\label{eq:microcanonical-saddle-equations}
\end{equation}

\begin{figure}
    \centering
    \includegraphics[width=1.0\linewidth]{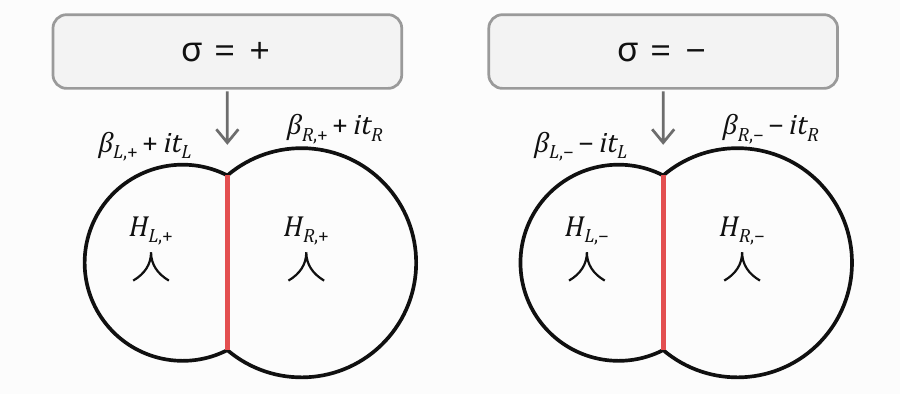}
    \caption{The PETS return amplitude ($\sigma=+$) and its complex conjugate
    ($\sigma=-$) specify the two asymptotic boundary conditions.
    In each panel, the red curve represents a spherically symmetric thin shell joining two BTZ patches with complex angular
    contours and conical defects at the horizons.
    The connected saddle for the return probability glues $H_{a,+}$ to $H_{a,-}$
    for each $a=L,R$.}
    \label{fig:btz-defect}
\end{figure}

We solve these equations in three steps. First, we construct
a local geometry satisfying the first two equations
everywhere except at the horizons. We then impose matching conditions on the conical angles at the corresponding horizons and glue the two geometries so that the equations of motion are satisfied everywhere. Finally, we solve the last equation to determine the boundary lengths $\beta_{a,\sigma}$.
The two boundary configurations
are shown in \mbox{\figref{fig:btz-defect}}, and the connected saddle
is shown in \mbox{\figref{fig:btz-bulk}}.

\subsection{BTZ geometry and thin-shell junction conditions}
\label{sec:local-geometry-shell-junction}

The local Einstein equations and the shell junction conditions
take the same form for $\sigma=+$ and $\sigma=-$.
We therefore set $\sigma=+$ in this subsection and determine how the shell
joins the $L$ and $R$ regions in the left panel of \mbox{\figref{fig:btz-defect}}.

Away from the matter shell and the horizons, the
solution is given by the nonrotating BTZ metric,
\begin{equation}
    ds_a^2
    =
    f_a(r)dz_a^2
    +\frac{dr^2}{f_a(r)}
    +r^2d\phi^2,
    \qquad
    f_a(r)=r^2-r_a^2,
    \quad \phi\sim\phi+2\pi,
    \label{eq:btz-local-line-element}
\end{equation}
where $r_a^2=8GM_a$ and $a=L,R$.

The two black hole regions are joined across the
matter shell according to the Israel junction conditions~\cite{Israel:ThinShells:1966},
\begin{equation}
    h_{ij}^{L}=h_{ij}^{R},
    \qquad
    \sum_{a=L,R}
    \left(K_{ij}^{a}-K^{a}h_{ij}\right)
    =-8\pi G S_{ij},
    \label{eq:israel-junction-conditions}
\end{equation}
where the normal vectors point outward from the retained
regions on both sides.

For a spherically symmetric dust shell parametrized by
its Euclidean proper length $s$, the induced metric and
surface stress tensor are
\begin{equation}
    h_{ij}dx^idx^j=ds^2+R(s)^2d\phi^2,
    \qquad
    S_{ij}=\frac{m}{2\pi R}u_i u_j.
    \label{eq:btz-shell-induced-metric-stress}
\end{equation}
The continuity of the induced metric and the Israel
junction conditions reduce to
\begin{equation}
\begin{aligned}
    f_a(R)^2\dot{z}_a^2
    &=f_a(R)-\dot{R}^2,
    \\
    f_L(R)\dot{z}_L+f_R(R)\dot{z}_R
    &=4Gm,
\end{aligned}
\label{eq:btz-shell-junction-equations}
\end{equation}
where the dot denotes a derivative with respect to $s$.
Solving these equations gives
\begin{equation}
\begin{aligned}
    f_L(R)\dot{z}_L
    &=2Gm+\frac{M_R-M_L}{m},
    \\
    f_R(R)\dot{z}_R
    &=2Gm+\frac{M_L-M_R}{m}.
\end{aligned}
\label{eq:btz-shell-junction-coefficients}
\end{equation}

We focus on the branch on which both expressions are
positive, so that both horizons are retained in the
geometry. This requires
\begin{equation}
    2Gm^2>|M_L-M_R|.
    \label{eq:btz-shell-two-horizon-condition}
\end{equation}

The radial trajectory of the shell is then determined by
\begin{equation}
    \dot{R}^2=R^2-R_*^2,
    \label{eq:btz-shell-turning-radius}
\end{equation}
where
\begin{equation}
\begin{aligned}
    R_*^2
    &=
    8GM_L+
    \left(2Gm+\frac{M_R-M_L}{m}\right)^2
    \\
    &=
    8GM_R+
    \left(2Gm+\frac{M_L-M_R}{m}\right)^2.
\end{aligned}
    \label{eq:btz-shell-turning-radius-in-masses}
\end{equation}
Choosing $s=0$ at the turning point, the solution is
\begin{equation}
    R(s)=R_*\cosh s.
    \label{eq:btz-shell-trajectory}
\end{equation}

Of particular importance for the double-cone construction
are the Euclidean time intervals subtended by the shell
on the two sides,
\begin{equation}
    \alpha_a
    =
    \int_{-\infty}^{\infty}ds\,\dot{z}_a
    =
    \frac{2}{r_a}\arcsin\frac{r_a}{R_*}.
    \label{eq:btz-shell-euclidean-interval}
\end{equation}
At fixed black hole masses, the corresponding angular
intervals $r_a\alpha_a$ decrease as the shell mass
increases.

This determines the local geometry for given black hole
masses and shell mass. However, the complex time
identifications generally give rise to conical defects
at the horizons. The remaining task is to construct a
connected geometry in which these defects are resolved
and the microcanonical saddle-point conditions are
satisfied.

\subsection{Horizon matching and the double-cone construction}
\label{sec:connected-saddle-construction}

Following Stanford and Yang~\cite{Stanford:Yang:HandleDisk:2026},
we construct a connected geometry by pairing the
horizons $H_{a,+}$ and $H_{a,-}$ shown
in \mbox{\figref{fig:btz-defect}}.

For each side $a=L,R$, the two black hole regions
to be joined are taken to have the same mass $M_a$.
Introducing the signed radial coordinate $\rho_a$
through $r=r_a\cosh\rho_a$, we write the local metric as
\begin{equation}
    ds_a^2
    =
    d\rho_a^2
    +r_a^2\sinh^2\rho_a\,dz_a^2
    +r_a^2\cosh^2\rho_a\,d\phi^2.
    \label{eq:btz-signed-radius}
\end{equation}
The two copies can then be connected by extending
$\rho_a$ from $-\infty$ to $+\infty$.

As in the original double-cone construction, the
degeneracy at $\rho_a=0$ is avoided by deforming the
radial integration contour into the complex plane,
\begin{equation}
    \rho_a=x_a+i\epsilon_a(x_a),
    \qquad x_a\in\mathbb{R}.
    \label{eq:btz-radial-contour}
\end{equation}
Here $\epsilon_a(x_a)$ is a small bump function supported
in a neighborhood of $x_a=0$ and vanishes elsewhere. The
analytically continued metric continues to satisfy
the local Einstein equations, while the Israel
junction conditions remain unchanged.

We have the
complex time identification
\begin{equation}
    z_a\sim z_a+P_a.
    \label{eq:btz-complex-time-identification}
\end{equation}

The local double-cone
construction requires $P_a$ to be purely imaginary,
as we will find explicitly in \mbox{\eqnref{eq:btz-double-cone-periods}}.
And the contour of $z_a$ need not be the same at different
radial positions. Near the matter shell, it is chosen to
accommodate the Euclidean segment required by the junction
conditions. As we approach the horizon, the contour is smoothly
deformed into one with a purely imaginary period, thereby ensuring
the twist symmetry of the double cone.

To glue the two cones, their complex opening angles
must match with opposite orientations. Since the two
copies have the same horizon radius, this requires
\begin{equation}
    \beta_{a,+}+it_a+\alpha_a
    =
    -(\beta_{a,-}-it_a+\alpha_a),
    \label{eq:btz-cone-angle-matching}
\end{equation}
or, equivalently,
\begin{equation}
    \beta_{a,+}+\beta_{a,-}+2\alpha_a=0.
    \label{eq:btz-period-matching}
\end{equation}

We now impose the remaining saddle-point conditions
on $\beta_{a,\sigma}$. Evaluating the gravitational
action on the connected geometry after renormalization,
we obtain
\begin{equation}
I[g,X]
    =
    \sum_{a=L,R}
    (\beta_{a,+}+\beta_{a,-})M_a
    +2W(M_L,M_R),
    \label{eq:btz-connected-action}
\end{equation}
where
\begin{equation}
    W(M_L,M_R)
    =
    2M_L\alpha_L+2M_R\alpha_R-2m\log R_*.
    \label{eq:btz-shell-action-W}
\end{equation}
The variation of the effective action with respect
to the boundary lengths gives
\begin{equation}
    \frac{\partial I_{\rm eff}}
    {\partial\beta_{a,\pm}}
    =
    M_a-E_a-2\beta_{a,\pm}(\Delta E_a)^2=0.
    \label{eq:btz-boundary-saddle-equations}
\end{equation}
Combining this with the geometric matching condition
in \eqnref{eq:btz-period-matching}, we obtain
\begin{equation}
\begin{aligned}
    \beta_{a,+}=\beta_{a,-}&=-\alpha_a,\\
    M_a&=E_a-2\alpha_a(\Delta E_a)^2.
\end{aligned}
    \label{eq:btz-microcanonical-saddle}
\end{equation}

The complex boundary lengths are therefore
\begin{equation}
    \tau_{a,\pm}=-\alpha_a\pm it_a,
    \label{eq:btz-complex-boundary-lengths}
\end{equation}
and the full periods of the two double cones reduce to
\begin{equation}
    P_L=it_L,
    \qquad P_R=it_R.
    \label{eq:btz-double-cone-periods}
\end{equation}

\begin{figure}[htbp]
    \centering
    \includegraphics[width=.48\linewidth]{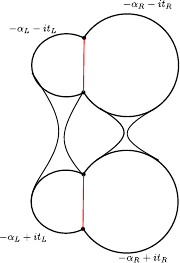}
    \caption{The connected saddle for the PETS return
    probability in three-dimensional gravity. The
    two double cones have Lorentzian periods $t_L$
    and $t_R$ and are joined by two spherically symmetric thin shells,
    represented by the red curves.}
    \label{fig:btz-bulk}
\end{figure}

The negative value of $\beta$ may seem unusual, but its
origin is quite natural from the boundary perspective.
In an ordinary partition function, the density of states
contributes a positive entropy term to the exponent.
For the ramp contribution associated with the double cone,
this entropy contribution disappears after Fourier transforming
the connected spectral correlations, while the entropy
suppression of the matter matrix elements implied by ETH
remains. In our case, the remaining exponent decreases
with energy, leading to a negative saddle-point value
of $\beta$.

In the bulk, the Euclidean time intervals associated with
the matter shells are compensated by the boundary
preparation lengths, leaving purely Lorentzian periods
for the two double cones.

The resulting connected geometry consists of two
double cones, with independent Lorentzian periods
$t_L$ and $t_R$, joined by two matter shells, as
illustrated in \figref{fig:btz-bulk}.

\subsection{The on-shell action and time-translation zero modes}
\label{sec:on-shell-action-zero-modes}

Having constructed the connected saddle, we now
evaluate its contribution to the PETS return
probability. The on-shell effective action is
\begin{equation}
    I_{\rm eff}
    =
    2W(M_L,M_R)
    +2\sum_{a=L,R}\alpha_a^2(\Delta E_a)^2.
    \label{eq:btz-on-shell-effective-action}
\end{equation}

Importantly, the on-shell action is independent of
both evolution times. For each double cone, the relative Lorentzian time
translation between the two copies is not fixed by
the local equations of motion. Since the gluing takes
place away from the matter shells, the relative time
translations on the left and right sides can be varied
independently without changing the local shell
geometries or the on-shell action.

These two relative time translations, denoted by
$\delta t_L$ and $\delta t_R$, are periodic,
\begin{equation}
    \delta t_L\sim\delta t_L+|t_L|,
    \qquad
    \delta t_R\sim\delta t_R+|t_R|.
    \label{eq:btz-zero-mode-periods}
\end{equation}

As in the reduced phase-space treatment of the two-sided Schwarzschild black hole \mbox{\cite{Kuchar:Schwarzschild:1994,Chen:2023hra}}, the PETS geometry admits a similar phase-space description,
but now with two canonical pairs $(M_a,\delta t_a)$, $a=L,R$,
consistent with the Hamiltonian reduction of spherically symmetric gravity
coupled to a massive thin shell~\cite{Friedman:MassiveDustShell:1997,Hajicek:GravitatingShell:1998}.
Using the corresponding phase-space measure, the
integration over the two zero modes gives
\begin{equation}
    \int_0^{|t_L|}\frac{d\delta t_L}{2\pi}
    \int_0^{|t_R|}\frac{d\delta t_R}{2\pi}
    =
    \frac{|t_Lt_R|}{(2\pi)^2}.
    \label{eq:btz-zero-mode-integral}
\end{equation}

Following the reduced phase-space approach~\cite{Chen:2023hra}, we sum over
the family of nearby classical geometries parametrized by
the black hole masses and their conjugate relative time
shifts. The mass fluctuations are weighted by the Gaussian
energy windows defined in \eqnref{eq:microcanonical-return-observable}.
We thus obtain
\begin{equation}
\begin{aligned}
    &\left|Y_{E_L,E_R}(t_L,t_R)\right|^2_{\mathrm{ramp}}
    \\
    &\simeq
    \frac{|t_Lt_R|}{(2\pi)^2}
    \int dM_L\,dM_R\,e^{-2W(M_L,M_R)}
    \\
    &\quad\times
    \frac{
    \exp\left[
    -\frac{(M_L-E_L)^2}{2(\Delta E_L)^2}
    -\frac{(M_R-E_R)^2}{2(\Delta E_R)^2}
    \right]
    }{16\pi^2(\Delta E_L)^2(\Delta E_R)^2}.
\end{aligned}
\label{eq:btz-windowed-ramp}
\end{equation}
The stationary conditions of the mass integrals
reproduce \eqnref{eq:btz-microcanonical-saddle}.

If we further require $\Delta E_a \ll \beta_{\mathrm{BH},a}^{-1}$, where $\beta_{\mathrm{BH},a}$ is the inverse Hawking
temperature of the corresponding black hole,
the variation of $W(M_L,M_R)$ across the energy windows
can be neglected, and the remaining Gaussian integrals
can be evaluated explicitly, giving
\begin{equation}
    \left|Y_{E_L,E_R}(t_L,t_R)\right|^2_{\mathrm{ramp}}
    \simeq
    \frac{|t_Lt_R|}{(2\pi)^2}
    \frac{e^{-2W(E_L,E_R)}}
    {8\pi\Delta E_L\Delta E_R}.
    \label{eq:btz-narrow-window-ramp}
\end{equation}

The normalization follows from the microcanonical
Euclidean PETS path integral with the same energy
projections. At leading semiclassical order, using the relation
$e^{S(E)}\simeq\rho(E)\Delta E$, we have
\begin{equation}
\begin{aligned}
Y_{E_L,E_R}(0,0)
&\simeq
\rho(E_L)\rho(E_R)e^{-W(E_L,E_R)}
\\
&\simeq
\frac{e^{S(E_L)+S(E_R)-W(E_L,E_R)}}
{\Delta E_L\Delta E_R}.
\end{aligned}
\end{equation}

Finally, we obtain the normalized ramp contribution
\begin{equation}
\begin{aligned}
P^{\mathrm{mc}}(t_L,t_R)\big|_{\mathrm{ramp}}
&\simeq
\frac{|t_Lt_R|}
{32\pi^3\Delta E_L\Delta E_R
\, \rho(E_L)^2\rho(E_R)^2}
\\
&\simeq
\frac{|t_Lt_R|\Delta E_L\Delta E_R}{32\pi^3}
e^{-2S(E_L)-2S(E_R)}.
\end{aligned}
\label{eq:btz-normalized-microcanonical-ramp}
\end{equation}

The bilinear ramp thus follows directly from the
semiclassical geometry. The two relative time-translation
zero modes of the connected saddle are the Lorentzian
counterparts of the two independent twist degrees of
freedom encountered in the JT path integral. Although
the two double cones are coupled through the matter
shells, their relative time translations remain
independent, giving rise to the characteristic
$|t_Lt_R|$ dependence.

\section{Conclusions and discussion}
\label{sec:conclusions-discussion}

In this work, we studied the return probability of partially entangled thermal states, motivated by the general expectation from random matrix theory that universal spectral correlations should persist under suitable deformations of quantum states. We focused on the contribution to the return probability arising from these correlations.

We showed that the JT gravity path integral produces a bilinear ramp proportional to $|t_Lt_R|$ from a genus-one wormhole with two asymptotic boundaries. We further constructed a corresponding semiclassical saddle in BTZ gravity with backreaction from spherically symmetric thin shells, where two independent relative time-translation zero modes account for the same time dependence.

Our results provide a gravitational realization of the expected robustness of spectral correlations in the dynamics of black hole states beyond the thermofield double.

Note that our solution fails to satisfy the KSW
criterion~\cite{Kontsevich:Segal:2021,Witten:ComplexMetrics:2021}
due to the negative Euclidean time evolution.
For the on-shell handle disk, Stanford and Yang ~\cite{Stanford:Yang:HandleDisk:2026} showed
that matter fluctuations are nevertheless suppressed
at sufficiently late times.
We expect a similar mechanism to operate in our geometry,
although a detailed analysis of one-loop fluctuations
around the saddle remains to be carried out
(see~\cite{Chen:2023hra,Stanford:Yang:HandleDisk:2026}). It would also be nice to understand the other contributions to the late-time return probability and to investigate whether the same mechanism persists in more general higher-dimensional black hole geometries.

\section*{Declaration of AI use}

AI tools were used to assist with calculations, figure
preparation, and manuscript preparation. The author takes full
responsibility for the scientific content and conclusions
of this work.

\section*{Acknowledgments}
\label{sec:acknowledgments}
I thank Ping Gao, Cheng Peng, and Zhenbin Yang for helpful discussions. I thank Zhenbin Yang for his talk, from which I learned that the Saad wormhole could be realized as an on-shell saddle. This work was supported by the National Natural Science Foundation of China (Grant Nos.~12547163, 12675092, and 12175237).

\appendix

\section{The disk contribution to the return probability in JT gravity}
\label{sec:jt-disk}

We first briefly review the path integral formulation of
JT gravity and then compute the disk contribution to the
return probability $P(t_L,t_R)\big|_{\mathrm{disk}}$ by
analytically continuing the Euclidean two-point function.

JT gravity is a two-dimensional gravity theory. The Euclidean action of JT gravity is given by
\begin{equation}
\begin{aligned}
I[\Phi,g]
&=
-\frac{S_0}{2\pi}
\Bigg[
\underbrace{
\frac{1}{2}
\int_{\mathcal{M}} d^2x\,
\sqrt{g} R
+
\oint_{\partial\mathcal{M}} dx\,
\sqrt{h} K
}_{\text{topological term }=2\pi\chi(\mathcal{M})}
\Bigg]\\
&\quad-{}
\Bigg[
\underbrace{
\frac{1}{2}
\int_{\mathcal{M}} d^2x\,
\sqrt{g}\Phi(R+2)
}_{\text{sets }R=-2}
+
\underbrace{
\oint_{\partial\mathcal{M}} dx\,
\sqrt{h}\Phi(K-1)
}_{\text{boundary term}}
\Bigg].
\end{aligned}
\label{eq:jt-action}
\end{equation}

Here, $\Phi$ is the dilaton field. Since it appears linearly in the bulk action, classically, its equation of motion imposes
\begin{equation}
R=-2.
\label{eq:jt-curvature}
\end{equation}
Hence the bulk geometry is always locally $AdS_2$. Two dimensions are somewhat special in this respect. JT gravity can also be obtained from the dimensional reduction of higher-dimensional near-extremal black holes~\cite{Nayak:NearExtremal:2018}.

Given the action, the partition function is defined by the gravitational path integral as usual. Actually, even in the path integral sense, JT gravity has no local bulk degrees of freedom (as the path integral of $\Phi$ will set $R=-2$). Instead, the nontrivial dynamics is associated with the boundary curve, which can have different shapes even when its proper length is fixed~\cite{Maldacena:2016upp}. This is different from higher-dimensional gravity, where local bulk gravitational degrees of freedom are present.

At the disk level, the relevant configuration space is $\frac{\mathrm{Diff}(S^1)}{SL(2,\mathbb{R})}$. In other words, for a boundary with fixed proper length and topology $S^1$, the different boundary trajectories are parametrized by reparametrizations of the circle, modulo the $SL(2,\mathbb{R})$ isometries of $AdS_2$.
\begin{align}
    Z(\beta)&=e^{S_0} \int [D \Phi][D g]\, e^{\frac{1}{2}\int_\mathcal{M}d^2x\,\sqrt{g}\Phi(R+2)+\oint_{\partial \mathcal{M}}dx\,\sqrt{h}\Phi(K-1)} \label{eq:jt-disk-path-integral} \\
    &=e^{S_0} \int_{\mathrm{Diff}(S^1)/SL(2,\mathbb{R})} [Df]\, e^{C\int_{0}^{\beta}d\tau \{\mathrm{tan}\frac{\pi f(\tau)}{\beta},\tau\}}.
\label{eq:jt-disk-schwarzian-integral}
\end{align}

We work in the Poincar\'e coordinates of Euclidean $\mathrm{AdS}_2$,
\begin{equation}
    ds^2=\frac{dt^2+dz^2}{z^2}.
\label{eq:poincare-metric}
\end{equation}
The asymptotic boundary is parametrized by $(t(\tau),z(\tau))$, with $\tau\sim\tau+\beta$. We impose the boundary conditions
\begin{equation}
    g_{\tau\tau}\big|_{\partial\mathcal{M}}=\frac{1}{\epsilon^2},
    \qquad
    \Phi\big|_{\partial\mathcal{M}}=\frac{C}{\epsilon}.
\label{eq:jt-disk-boundary-conditions}
\end{equation}

Stanford and Witten~\cite{Stanford:2017thb} showed that $Z(\beta)$ is
one-loop exact, yielding
\begin{equation}
    Z(\beta)
    =
    \frac{e^{S_0}}{\sqrt{2\pi}}\left(\frac{C}{\beta}\right)^{3/2}
    \exp\left(\frac{2\pi^2 C}{\beta}\right).
\label{eq:jt-disk-partition-function}
\end{equation}

We now turn to matter fields. For our purposes, it suffices to consider the simplest case of a free scalar field.
\begin{equation}
I_{\mathrm{matter}}[\phi,g]
=
\frac{1}{2}
\int d^2x\,\sqrt{g}
\left[
(\partial \phi)^2
+
m^2 \phi^2
\right].
\label{eq:scalar-action}
\end{equation}

The full path integral is
\begin{align}
    Z(\beta,\phi_b)&=e^{S_0} \int [D \Phi][D g]\, e^{\frac{1}{2}\int_\mathcal{M}d^2x\,\sqrt{g}\Phi(R+2)+\oint_{\partial \mathcal{M}}dx\,\sqrt{h}\Phi(K-1)}\notag\\
    &\qquad {}\times\int [D \phi]e^{-\frac{1}{2}
\int d^2x\,\sqrt{g}
\left[
(\partial \phi)^2
+
m^2 \phi^2
\right]} \label{eq:jt-matter-path-integral} \\
    &=e^{S_0}\int_{\mathrm{Diff}(S^1)/SL(2,\mathbb{R})} [Df]\, e^{C\int_{0}^{\beta}d\tau \{\mathrm{tan}\frac{\pi f(\tau)}{\beta},\tau\}}Z_{\mathrm{matter}}(\phi_b,f).
\label{eq:jt-matter-schwarzian-integral}
\end{align}
We could see the coupling between JT gravity and matter is thus encoded
in the boundary reparametrization $f$. For a given $f$, we obtain
\begin{equation}
    Z_{\mathrm{matter}}(\phi_b,f)
    =
    \exp\left[
    \frac{1}{2}\int d\tau_1\,d\tau_2\,
    K_f(\tau_1,\tau_2)
    \phi_b(\tau_1)\phi_b(\tau_2)
    \right],
\label{eq:scalar-generating-functional}
\end{equation}
where, with an appropriate operator normalization,
\begin{equation}
\begin{aligned}
    K_f(\tau_1,\tau_2)
    &=
    \left[
    \frac{\pi^2 f'(\tau_1)f'(\tau_2)}
    {\beta^2\sin^2\frac{\pi(f(\tau_1)-f(\tau_2))}{\beta}}
    \right]^\Delta.
\end{aligned}
\label{eq:schwarzian-bilocal-kernel}
\end{equation}
The unnormalized two-point function which is dual to $\phi$ is then given by
\begin{equation}
\begin{aligned}
    \left\langle
    \mathcal{O}(\tau_1)\mathcal{O}(\tau_2)
    \right\rangle_\beta
    &=
    \left.
    \frac{\delta^2 Z(\beta,\phi_b)}
    {\delta\phi_b(\tau_1)\delta\phi_b(\tau_2)}
    \right|_{\phi_b=0}.
\end{aligned}
\label{eq:jt-two-point-source-derivative}
\end{equation}

The final result is~\cite{Mertens:2017mtv,Mertens:JTReview:2023}
\begin{equation}
\begin{aligned}
\left\langle\mathcal{O}(\tau_1)\mathcal{O}(\tau_2)\right\rangle_\beta
&=
\frac{e^{S_0}}{8\pi^4(2C)^{2\Delta-2}\Gamma(2\Delta)}
\int_0^\infty
\prod_{i=1}^2
\left[\mathrm{d}E_i\,\sinh\!\left(2\pi\sqrt{2CE_i}\right)\right]
\\
&\quad\times
e^{-\tau E_1-(\beta-\tau)E_2}
\Gamma\!\left(\Delta \pm i\sqrt{2CE_1} \pm i\sqrt{2CE_2}\right),
\end{aligned}
\label{eq:jt-disk-two-point}
\end{equation}
where $\tau=\tau_1-\tau_2$, with $0<\tau<\beta$. Note that this expression remains valid for heavy operators with scaling dimensions $\Delta$ of order $C$~\cite{Lam:2018pvp}.

Continuing the two Euclidean intervals as in \eqnref{eq:pets-return-trace}, we obtain the late-time
return probability at the disk level,
\begin{equation}
    P(t_L,t_R)\big|_{\mathrm{disk}}
    \simeq
    \left[
    \frac{(2C)^{6-4\Delta}\Gamma(\Delta)^8}
    {64\pi^2\Gamma(2\Delta)^2}
    \right]
    \frac{e^{2S_0}}{Z_{\mathcal{O}}(\beta_L,\beta_R)^2}
    \frac{1}{|t_Lt_R|^3}\sim \frac{1}{|t_Lt_R|^3}.
\label{eq:jt-disk-late-time-probability}
\end{equation}
This power-law decay originates from the square-root
behavior of the spectral density near the lower edge
of the spectrum, $\rho(E)\propto\sqrt{E}$. This shows that the return probability still decays at the disk level, even when quantum gravitational effects are taken into account.

\section{Derivation of the trumpet wavefunction}
\label{app:JT}

To determine the corresponding trumpet wavefunction
$\psi^{\mathrm{tr}}_\beta(\ell,b)$~\cite[App.~A]{Saad:LateTime:2019}, we first consider an ordinary
trumpet geometry cut along an open geodesic homotopic to a
segment of the asymptotic boundary. This yields a disk fragment
and a trumpet with an additional open geodesic boundary.
Gluing the two pieces back together gives
\begin{equation}
    Z^{\mathrm{tr}}(\beta_1+\beta_2,b)
    =
    \int_{-\infty}^{\infty} e^\ell\,d\ell\,
    \psi^{\mathrm{tr}}_{\beta_1}(\ell,b)
    \psi^{\mathrm{disk}}_{\beta_2}(\ell),
    \label{eq:trumpet-disk-wavefunction-gluing}
\end{equation}
where $\psi^{\mathrm{disk}}_\beta(\ell)$ denotes the disk
wavefunction with an asymptotic boundary segment of length
$\beta$ and an open geodesic boundary of renormalized length
$\ell$. Here and below, the topological factors are kept
separate from the wavefunctions.

The disk wavefunction admits the spectral decomposition
\begin{equation}
    \psi^{\mathrm{disk}}_\beta(\ell)
    =
    \int_0^\infty dE\,
    \rho(E)e^{-\beta E}\psi_E(\ell),
    \label{eq:disk-wavefunction-spectral-decomposition}
\end{equation}
where $\rho(E)$ is the disk spectral density without
the topological factor $e^{S_0}$, and $\psi_E(\ell)$ is
the energy eigenfunction in the geodesic-length basis,
satisfying
\begin{equation}
    \int_{-\infty}^{\infty} e^\ell\,d\ell\,
    \psi_E(\ell)\psi_{E'}(\ell)
    =
    \frac{\delta(E-E')}{\rho(E)}.
    \label{eq:length-basis-energy-orthogonality}
\end{equation}

Comparing the gluing relation in
\eqnref{eq:trumpet-disk-wavefunction-gluing}
with the spectral representation of the trumpet partition function,
\begin{equation}
    Z^{\mathrm{tr}}(\beta,b)
    =
    \int_0^\infty \frac{dk}{\pi}
    \cos(bk)e^{-\beta\frac{k^2}{2C}},
    \label{eq:trumpet-partition-spectral-integral}
\end{equation}
and making use of the orthogonality of the energy eigenfunctions,
one obtains
\begin{equation}
    \psi^{\mathrm{tr}}_{\beta}(\ell,b)
    =
    \int_0^\infty \frac{dk}{\pi}
    \cos(bk)
    e^{-\beta\frac{k^2}{2C}}
    \psi_E(\ell),
    \qquad E=\frac{k^2}{2C},
    \label{eq:trumpet-wavefunction}
\end{equation}
where
\begin{equation}
    \psi_E(\ell)
    =
    \langle\ell|E\rangle
    =
    2\sqrt{2}e^{-\ell/2}
    K_{2ik}(4Ce^{-\ell/2}).
    \label{eq:length-basis-wavefunction}
\end{equation}

\bibliographystyle{JHEP}
\bibliography{references}

\end{document}